# Coupling Exact and Inexact Newton Iterations with a Right-Preconditioned Subspace Quantum Linear Solver for Fully Implicit Two-Phase Reservoir Simulation

Xiang Rao[1,2,3,4]*, Yuxuan Shen[4], Ziyi Yang[4], Ziao Ren[4]

1. School of Petroleum Engineering, Yangtze University, Wuhan 430100, China
2. School of Computer Science, Yangtze University, Jingzhou 434023, China
3. State Key Laboratory of Low Carbon Catalysis and Carbon Dioxide Utilization (Yangtze University), Wuhan 430100, China
4. College of Future Technology, Yangtze University, Wuhan 430100, China

*Corresponding author. Email: raoxiang0103@163.com; raoxiang@yangtzeu.edu.cn*

**Abstract:** We develop two hybrid solvers for fully implicit two-phase reservoir simulation by coupling exact and inexact Newton iterations with a right-preconditioned subspace iterative quantum linear solver. In both methods, sparse incomplete LU right preconditioning and Krylov projection compress each high-dimensional Jacobian system onto a small dense subspace. A quantum routine then solves this reduced system using an ancilla-free real-amplitude variational ansatz, multi-step orthogonal residual recursion, and QRAM-free spanning-tree sparse state tomography. To avoid wasted circuit calls while waterflood fronts undergo step damping, the inexact Newton-quantum variant links its inner and outer tolerances adaptively and stops variational training early once a target loss is met. We benchmark both methods against a sparse direct solver and an equal-dimension exact restarted GMRES solver. Across all tests, the exact Newton-quantum method agrees with classical GMRES to within $10^{-12}$ to $10^{-8}$ in relative oil saturation. Meanwhile, the inexact variant reduces quantum circuit evaluations by 50.2% to 80.1% relative to the exact variant. In a strongly heterogeneous case where the Jacobian condition number increases 34.4-fold over the homogeneous baseline, it also reduces outer subspace restarts by over 60%. On a three-dimensional SPE 10 submodel with five injectors and four producers, both methods lower peak memory by 75.7% relative to the direct solver and achieve linear-solve speedups of 18.44× and 13.58×, respectively, under classical CPU circuit simulation, with the exact variant staying within 3.2% of the total runtime of classical restarted GMRES. Overall, the two variants provide a practical near-term quantum workflow for multiphase flow in porous media with a clear trade-off between wall-clock runtime and quantum circuit budget.

**Keywords:** Reservoir numerical simulation, Quantum linear solver, Newton-Raphson method, Inexact Newton method.

## 1 Introduction

Multiphase flow in porous media underlies a wide range of subsurface engineering applications, including groundwater management [1], geological carbon dioxide sequestration in deep saline aquifers [2], underground hydrogen storage [3], and conventional and unconventional hydrocarbon recovery [4-6]. Among the mathematical formulations for waterflooding and gas injection, immiscible oil-water two-phase flow in slightly compressible porous media is the standard baseline model [4, 5]. Unlike single-phase Darcy flow, which reduces to linear pressure diffusion, oil-water transport involves strong nonlinear coupling between phases. Buckley and Leverett [7] showed through fractional flow theory that water cut depends nonconvexly on saturation, producing self-sharpening displacement fronts. Corey [8] later introduced a power-law relative permeability correlation to describe how phase mobilities vary with water saturation. To preserve local mass conservation across heterogeneous rock with steep near-well gradients while removing explicit time-step limits, modern reservoir simulators [9-11] commonly discretize the governing equations with the cell-centered finite volume method (FVM) [12]. Well source and sink terms are typically handled with Peaceman's equivalent well-block pressure model [13, 14], with extensions to anisotropic and fractured formations [15, 16]. Under fully implicit time stepping, the discrete conservation laws form a tightly coupled nonlinear system for gridblock pressures and water saturations, which is usually solved via damped Newton-Raphson (NR) iterations [17-19]. Because FVM stencils connect each cell only to its face-sharing neighbors, every Newton linearization produces a large, sparse, nonsymmetric block-banded Jacobian matrix. Over a full waterflood simulation, multiple nonlinear iterations are needed at each time step, and each iteration requires a sparse linear solve. Consequently, solving these linear systems accounts for most of the runtime and memory cost in fully implicit reservoir simulation [5, 6, 20].

Classical numerical linear algebra offers two main routes for large sparse linear systems: direct elimination and Krylov subspace iteration [21]. Direct solvers build on Gaussian elimination and LU factorization. For sparse problems, George [22] proposed nested dissection ordering to limit fill-in, while multifrontal elimination [23] and the supernodal partial-pivoting SuperLU solver of Demmel et al. [24] proved robust for small and medium two-dimensional grids. Once a mesh grows past tens of thousands of cells or moves into three dimensions, however, the larger graph separators generate heavy fill-in in the triangular factors. Peak memory and factorization time then grow superlinearly. To avoid this memory ceiling, Krylov methods such as GMRES [25] and BiCGSTAB [26] have become the standard choice for large nonsymmetric sparse systems. Still, coupling nearly elliptic pressure equations with nearly hyperbolic saturation transport makes reservoir Jacobians badly conditioned. Researchers have addressed this with dual-threshold incomplete LU factorization [27], incomplete Gaussian elimination preconditioning [28], two-stage constrained pressure residual (CPR) preconditioners [20], and algebraic dynamic multilevel methods [29]. On the nonlinear side, Dembo et al. [30] established local convergence theory for inexact Newton methods, and Eisenstat and Walker [31] introduced an adaptive forcing term based on successive nonlinear residual ratios. Even with these mature classical tools, large three-dimensional multiphase problems remain expensive. In benchmarks like SPE 10 [32], permeability spans more than seven orders of magnitude, and a full run demands hundreds of severely ill-conditioned sparse linear solves.

Meanwhile, quantum computing has attracted growing interest as a way to accelerate linear algebra through superposition and entanglement. Early fault-tolerant results, notably Shor's factoring algorithm [33], showed the theoretical speedup potential of quantum hardware. Present-day devices, however, remain in the noisy intermediate-scale quantum (NISQ) regime described by Preskill [34], where qubit counts and gate fidelities are still limited. For such hardware, variational quantum algorithms such as the variational quantum eigensolver of Peruzzo et al. [35] pair shallow parameterized circuits with classical optimization and are now widely used for near-term computation and machine learning [36-41]. For linear systems, Harrow et al. [42] introduced the HHL algorithm, which achieves logarithmic scaling in matrix size for sparse, well-conditioned matrices. Later work added sparse preconditioning to ease condition-number dependence [43], and refined precision and scaling via linear combinations of unitaries [44] and quantum singular value transformation [45]. In practice, these fault-tolerant solvers still require deep controlled-unitary circuits and scalable quantum random access memory (QRAM), neither of which is available yet [46]. To target NISQ hardware, Bravo-Prieto et al. [47] and Xu et al. [48] proposed the variational quantum linear solver (VQLS), which trains a shallow ansatz against a projection cost function. Quantum linear and nonlinear solvers have since been tested on dissipative nonlinear differential equations [49, 50], advection-diffusion and transient PDEs [51-53], as well as hydrologic inverse problems and single-phase fracture-network flow [54, 55]. Within porous media mechanics, Rao et al. [56, 57] modified a hardware-efficient ansatz to run VQLS on reservoir pressure diffusion, advection-dominated two-phase flow, and linear elasticity, and later embedded it into streamline waterflooding simulation [58]. More recently, extending earlier quantum finite volume work [60], Chen et al. [59] proposed an iterative quantum linear solver (Iterative-QLS) that pairs classical Krylov subspace reduction with recursive residual refinement and a QRAM-free spanning-tree sparse state tomography scheme inspired by classical shadows [61]. Their tests on a superconducting quantum processor solved steady CFD finite volume systems accurately with only a few qubits and good noise tolerance.

Because repeated sparse Jacobian solves dominate fully implicit two-phase reservoir simulation, subspace quantum linear solvers are well suited for the inner linear step of NR iteration. In this study, we couple exact and inexact NR iterations with a right-preconditioned subspace iterative quantum linear solver to form two hybrid schemes, namely the exact Newton-quantum method and the inexact Newton-quantum method. Both schemes address multi-scale two-phase Jacobian coupling through row infinity-norm equilibration and sparse incomplete LU right preconditioning. The exact method maintains a fixed tight linear tolerance to minimize outer nonlinear iterations, whereas the inexact method combines an adaptive forcing term, coupled inner-outer tolerances, and target-loss early stopping to avoid wasted circuit evaluations during damped waterflood steps. Both solvers are evaluated against classical baselines across two-dimensional waterflooding problems and a three-dimensional SPE 10 submodel, clarifying the trade-off between wall-clock efficiency and quantum circuit budget.

The remainder of this paper is organized as follows. Section 2 presents the oil-water two-phase governing equations, well source-sink terms, and fully implicit FVM discretization. Section 3 describes the exact and inexact Newton schemes, the subspace quantum linear solver, and the preconditioning and convergence controls. Section 4 compares the proposed hybrid quantum-classical methods against classical direct and preconditioned iterative solvers across three benchmark cases. Section 5 summarizes our findings and outlines future work.

# 2 Two-Phase Reservoir Flow Model and Finite Volume Discretization

## 2.1 Governing Equations of Oil-Water Two-Phase Flow

Consider a porous reservoir domain $\Omega \subset \mathrm{R}^d$ with spatial dimension $d \in \{2,3\}$, whose pore space is saturated by immiscible liquid water $\alpha = w$ and oil $\alpha = o$. Under isothermal conditions and neglecting gravity and capillary pressure, combining mass conservation with multiphase Darcy's law yields the governing partial differential equations for oil-water two-phase flow with well source-sink terms [4-6]:

$$\frac{\partial(\phi b_\alpha S_\alpha)}{\partial t} - \nabla \cdot (b_\alpha \lambda_\alpha \boldsymbol{K} \nabla p) = q_\alpha, \quad \alpha \in \{w, o\}, \tag{1}$$

where $t$ is simulation time, $p$ is pore fluid pressure, $S_\alpha$ is the saturation of phase $\alpha$, $\phi$ is effective rock porosity, $b_\alpha$ is the inverse formation volume factor of phase $\alpha$, $\boldsymbol{K}$ is the axis-aligned absolute permeability tensor, $\lambda_\alpha$ is the mobility of phase $\alpha$, and $q_\alpha$ is the volumetric well source-sink rate per unit reservoir volume at standard conditions, taken as positive for injection and negative for production. The saturations and phase mobilities satisfy

$$S_w + S_o = 1, \quad \lambda_\alpha(S_w) = \frac{k_{r\alpha}(S_w)}{\mu_\alpha}, \tag{2}$$

where $k_{r\alpha}$ and $\mu_\alpha$ denote the relative permeability and viscosity of phase $\alpha$, respectively, and $\lambda_t = \lambda_w + \lambda_o$ is the total mobility. We eliminate oil saturation $S_o$ through $S_o = 1 - S_w$ from Eq. (2), leaving pressure $p$ and water saturation $S_w$ as the two independent primary unknowns. Under slightly compressible rock and fluid models, porosity and the inverse formation volume factors vary linearly with pressure [5, 6]:

$$\phi(p) = \phi_0[1 + c_r(p - p_{\mathrm{ref}})], \quad b_\alpha(p) = 1 + c_\alpha(p - p_{\mathrm{ref}}), \tag{3}$$

where $p_{\mathrm{ref}}$ is the reference pressure, $\phi_0$ is the porosity at the reference pressure, $c_r$ is the rock pore compressibility, and $c_w$ and $c_o$ are the water and oil compressibilities. Relative permeability is a strongly nonlinear function of $S_w$ and is represented by the classical normalized Corey power-law model [8]:

$$k_{\mathrm{rw}}(S_w) = k_{\mathrm{rw}}^0 {S_e}^{n_w}, \quad k_{\mathrm{ro}}(S_w) = k_{\mathrm{ro}}^0 (1 - S_e)^{n_o}, \quad S_e = \frac{S_w - S_{\mathrm{wc}}}{1 - S_{\mathrm{wc}} - S_{\mathrm{or}}}, \tag{4}$$

where $S_e \in [0,1]$ is the normalized effective water saturation, $S_{\mathrm{wc}}$ and $S_{\mathrm{or}}$ are the irreducible water saturation and residual oil saturation, $k_{\mathrm{rw}}^0$ and $k_{\mathrm{ro}}^0$ are the endpoint relative permeabilities of water and oil, and $n_w$ and $n_o$ are the corresponding Corey exponents.

For the well source-sink terms on the right-hand side of Eq. (1), we set $q_w = q_o = 0$ in all non-well cells. Let $q_{\mathrm{inj}} \geq 0$ denote the pure-water injection rate per unit reservoir volume at standard conditions and $q_{\mathrm{prod}} \geq 0$ denote the total liquid production rate. An injection cell injects water exclusively, whereas the water and oil rates withdrawn from a production cell are apportioned automatically according to the standard-condition mobility fraction, namely the water cut $f_w$ [4, 6]:

$$(q_w, q_o)_{\mathrm{inj}} = \left(q_{\mathrm{inj}}, 0\right), \quad (q_w, q_o)_{\mathrm{prod}} = \left(-f_w q_{\mathrm{prod}}, -(1 - f_w) q_{\mathrm{prod}}\right), \quad f_w = \frac{b_w \lambda_w}{b_w \lambda_w + b_o \lambda_o}. \tag{5}$$

When a three-dimensional vertical well penetrates multiple heterogeneous layers, all perforated layers along the same wellbore share a common bottom-hole pressure (BHP), and layer rates are coupled through the Peaceman well index and local pressure drawdown [14]. Together with prescribed constant-pressure or no-flow outer boundary conditions, Eqs. (1) to (5) define the mathematical model for oil-water two-phase reservoir flow.

## 2.2 Fully Implicit Finite Volume Discretization

The reservoir domain $\Omega$ is partitioned into $N_c$ non-overlapping cells $\Omega_i$, where cell $i$ has volume $V_i$ and face-sharing neighbor index set $N(i)$. Over time step $[t^n, t^{n+1}]$ with step size $\Delta t = t^{n+1} - t^n$, we integrate Eq. (1) over cell $\Omega_i$, apply the Gauss divergence theorem, and apply first-order backward Euler fully implicit discretization in time with $t^n$ denoting the previous time level. Across the shared interface along coordinate direction $d$ between adjacent cells $i$ and $j \in N(i)$, the implicit standard-condition phase volumetric flux is computed via the two-point flux approximation (TPFA) [10, 12]:

$$F_{\alpha,ij}^{n+1} = T_{ij}(b_\alpha \lambda_\alpha)_{ij}^{\mathrm{up},n+1}\left(p_i^{n+1} - p_j^{n+1}\right), \quad T_{ij} = \frac{1}{2}\frac{2T_i T_j}{T_i + T_j} = \frac{T_i T_j}{T_i + T_j}, \tag{6}$$

where $T_i = K_{d,i}A_{ij}/d_i$ and $T_j = K_{d,j}A_{ij}/d_j$ are the half-cell transmissibilities from cells $i$ and $j$ to their shared face, $A_{ij}$ is the interface area, $d_i$ and $d_j$ are the normal centroid-to-face distances, and $K_{d,i}$ and $K_{d,j}$ are the normal permeability components. Taking $T_{ij}$ as half the harmonic mean of the two half-cell transmissibilities preserves normal flux continuity across permeability jumps. For advection-dominated transport, we evaluate the interface phase mobility $(b_\alpha \lambda_\alpha)_{ij}^{\mathrm{up},n+1}$ by first-order single-point upstream weighting based on the implicit pressure gradient so the scheme stays monotone and physically bounded [5, 6]:

$$(b_\alpha \lambda_\alpha)_{ij}^{\mathrm{up},n+1} = b_\alpha\left(p_i^{n+1}\right)\lambda_\alpha\left(S_{w,i}^{n+1}\right), \; p_i^{n+1} \geq p_j^{n+1}, \quad (b_\alpha \lambda_\alpha)_{ij}^{\mathrm{up},n+1} = b_\alpha\left(p_j^{n+1}\right)\lambda_\alpha\left(S_{w,j}^{n+1}\right), \; p_i^{n+1} < p_j^{n+1}.$$

(7)

Let $V_{\mathrm{p0},i} = V_i\phi_{0,i}$ be the reference pore volume of cell $i$ and $Q_{\alpha,i}^{n+1} = V_i q_{\alpha,i}^{n+1}$ be the cell-integrated phase volumetric well rate. We normalize the cell conservation equations by $V_{\mathrm{p0},i}/\Delta t$ to obtain the dimensionless pore-volume water and oil residual equations for cell $i$, linking time level $n+1$ to the previous level $n$:

$$R_{w,i}(\boldsymbol{u}^{n+1}) = \frac{\phi(p_i^{n+1})}{\phi_{0,i}} b_w(p_i^{n+1}) S_{w,i}^{n+1} - \frac{\phi(p_i^n)}{\phi_{0,i}} b_w(p_i^n) S_{w,i}^n + \frac{\Delta t}{V_{\mathrm{p0},i}} \left( \sum_{j \in N(i)} F_{w,ij}^{n+1} - Q_{w,i}^{n+1} \right) = 0, \tag{8}$$

$$R_{o,i}(\boldsymbol{u}^{n+1}) = \frac{\phi(p_i^{n+1})}{\phi_{0,i}} b_o(p_i^{n+1}) (1 - S_{w,i}^{n+1}) - \frac{\phi(p_i^n)}{\phi_{0,i}} b_o(p_i^n) (1 - S_{w,i}^n) + \frac{\Delta t}{V_{\mathrm{p0},i}} \left( \sum_{j \in N(i)} F_{o,ij}^{n+1} - Q_{o,i}^{n+1} \right) = 0. \tag{9}$$

When a model includes $N_w$ vertical wells under constant water-injection or total-liquid production control with unknown BHPs, well $w$ ($w = 1,2,\ldots,N_w$) perforates the cell set $C_w$ at a shared unknown BHP $p_{\mathrm{wf},w}^{n+1}$. Under the anisotropic Peaceman model [14], each perforated cell $i \in C_w$ has well index $W_{\mathrm{I},i}$. Its standard-condition phase well transmissibility is $T_{\alpha,i}^{n+1} = W_{\mathrm{I},i} b_\alpha(p_i^{n+1}) \lambda_\alpha(S_{w,i}^{n+1})$ ($\alpha \in \{w,o\}$) and its total well transmissibility is $T_{\mathrm{t},i}^{n+1} = T_{\mathrm{w},i}^{n+1} + T_{\mathrm{o},i}^{n+1}$. A rate-controlled injector supplies only water to each perforated cell, giving $Q_{\mathrm{w},i}^{n+1} = T_{\mathrm{t},i}^{n+1}(p_{\mathrm{wf},w}^{n+1} - p_i^{n+1})$ and $Q_{\mathrm{o},i}^{n+1} = 0$; a rate-controlled producer withdraws both phases in proportion to local transmissibility and drawdown, giving $Q_{\alpha,i}^{n+1} = -T_{\alpha,i}^{n+1}(p_i^{n+1} - p_{\mathrm{wf},w}^{n+1})$. Each rate-controlled well adds one rate-constraint equation to close $p_{\mathrm{wf},w}^{n+1}$:

$$R_{\mathrm{well},w}(\boldsymbol{u}^{n+1}, p_{\mathrm{wf},w}^{n+1}) = \sum_{i \in C_w} T_{\mathrm{t},i}^{n+1} (p_{\mathrm{wf},w}^{n+1} - p_i^{n+1}) - Q_{\mathrm{ctrl},w} = 0, \;\; w = 1,2,\ldots,N_w, \tag{10}$$

where $Q_{\mathrm{ctrl},w} = Q_{\mathrm{inj},w} > 0$ for a constant-rate injector and $Q_{\mathrm{ctrl},w} = -Q_{\mathrm{prod},w} < 0$ for a constant-rate producer. The complete coupled unknown vector therefore includes not only all cell pressures and water saturations, but also the unknown BHP vector $\boldsymbol{p}_{\mathrm{wf}} = \left[p_{\mathrm{wf},1}, p_{\mathrm{wf},2}, \ldots, p_{\mathrm{wf},N_w}\right]^{\mathrm{T}} \in \mathrm{R}^{N_w}$, forming a global nonlinear coupled system of dimension $2N_c + N_w$ together with Eqs. (8), (9), and the well equations above. Because each well equation is explicitly linear in $p_{\mathrm{wf},w}^{n+1}$, the BHP of every well can be solved algebraically and eliminated at each nonlinear iteration:

$$p_{\mathrm{wf},w}^{n+1} = \frac{\sum_{i \in C_w} T_{\mathrm{t},i}^{n+1} p_i^{n+1} + Q_{\mathrm{ctrl},w}}{\sum_{i \in C_w} T_{\mathrm{t},i}^{n+1}}. \tag{11}$$

We substitute this closed-form expression back into the perforated-cell well rates $Q_{\alpha,i}^{n+1}$ and assemble the exact cross-layer derivatives $\partial p_{\mathrm{wf},w} / \partial p_j$ and $\partial p_{\mathrm{wf},w} / \partial S_{w,j}$ for $j \in C_w$ via the chain rule. This eliminates the BHP unknowns from the global system while keeping full shared-BHP coupling across all perforated layers. Once a time step converges, Eq. (11) directly recovers the BHP history of every well.

We arrange the global unknown vector by grouping all $N_c$ cell pressures and water saturations into two blocks and stacking the corresponding water and oil residual equations, yielding a coupled fully implicit nonlinear system of size $N = 2N_c$:

$$\boldsymbol{R}(\boldsymbol{u}^{n+1}) = \boldsymbol{0}, \;\; \boldsymbol{u} = \left[p_1, p_2, \ldots, p_{N_c}, S_{\mathrm{w},1}, S_{\mathrm{w},2}, \ldots, S_{w,N_c}\right]^{\mathrm{T}} \in \mathrm{R}^N. \tag{12}$$

Each cell in Eqs. (8) and (9) connects only to its face-sharing neighbors. Taking analytical derivatives of Eq. (12) under this block ordering gives an $N \times N$ Jacobian $\boldsymbol{J} = \partial \boldsymbol{R} / \partial \boldsymbol{u}$ made of four $N_c \times N_c$ sparse blocks for the water and oil residual derivatives with respect to pressure and saturation. Each block is five-diagonal on two-dimensional Cartesian grids and seven-diagonal on three-dimensional multilayer grids. Even after adding cross-layer BHP derivatives from vertical wells, the total Jacobian nonzeros still scale linearly as $O(N)$ in $N$, keeping sparse matrix-vector products fast inside the outer Krylov solver.

# 3 Newton Iteration and Quantum Linear Solver Methodology

## 3.1 Exact and Inexact Newton Iterations

Over each time step $t^n \rightarrow t^{n+1}$, we solve Eq. (12) starting from the previous converged state $\boldsymbol{u}^{(0)} = \boldsymbol{u}^n$. Let $\boldsymbol{u}^{(k)}$ denote the iterate at Newton step $k$. A first-order Taylor expansion of $\boldsymbol{R}(\boldsymbol{u})$ around $\boldsymbol{u}^{(k)}$ yields an $N$-dimensional nonsymmetric block-sparse linear system for the increment $\Delta \boldsymbol{u}^{(k)}$ [5, 18]:

$$\boldsymbol{J}^{(k)} \Delta \boldsymbol{u}^{(k)} = -\boldsymbol{R}\left(\boldsymbol{u}^{(k)}\right), \;\; \boldsymbol{J}^{(k)} = \left.\frac{\partial \boldsymbol{R}}{\partial \boldsymbol{u}}\right|_{\boldsymbol{u}^{(k)}}. \tag{13}$$

Because of the nonlinear curvature of the Corey relative permeability curves in Eq. (4), the oil-water fractional flow curve exhibits a nonconvex inflection point near the advancing saturation front [7, 18, 19]. Applying a full Newton update directly can trigger tangent overshoot and oscillatory instability as the front crosses this inflection point. After computing the linear increment $\Delta \boldsymbol{u}^{(k)}$, we extract the first $N_c$ pressure increment components $\Delta \boldsymbol{p}^{(k)}$ and the remaining $N_c$ saturation increment components $\Delta \boldsymbol{S}_w^{(k)}$, determine a global damping factor $\omega_k \in (0,1]$ from the single-step physical limits $\Delta S_{\mathrm{w,max}}$ and $\Delta p_{\mathrm{max}}$, and perform a bounded state update [17, 19]:

$$\boldsymbol{u}^{(k+1)} = \boldsymbol{u}^{(k)} + \omega_k \Delta \boldsymbol{u}^{(k)}, \;\; \omega_k = \min\left(1, \frac{\Delta S_{\mathrm{w,max}}}{\left\|\Delta \boldsymbol{S}_w^{(k)}\right\|_\infty}, \frac{\Delta p_{\mathrm{max}}}{\left\|\Delta \boldsymbol{p}^{(k)}\right\|_\infty}\right). \tag{14}$$

The outer nonlinear iteration proceeds until the current residual satisfies either the relative convergence criterion $\left\|\boldsymbol{R}\left(\boldsymbol{u}^{(k)}\right)\right\|_2 / \left\|\boldsymbol{R}\left(\boldsymbol{u}^{(0)}\right)\right\|_2 \leq \varepsilon_{\mathrm{rel}}$ or the infinity-norm absolute criterion $\left\|\boldsymbol{R}\left(\boldsymbol{u}^{(k)}\right)\right\|_\infty \leq \varepsilon_{\mathrm{abs}}$.

We control the coupling accuracy between the Newton linear system Eq. (13) and the inner quantum solver through two variants: the exact Newton-quantum method and the inexact Newton-quantum method. In the exact Newton-quantum method, the linear relative residual tolerance stays fixed at a tight threshold $\eta_k \equiv \eta_{\mathrm{exact}} \ll 1$ on every Newton step, so the quantum subspace solver approximates the exact tangent direction closely. This keeps the local quadratic convergence and low outer Newton count of classical exact Newton. It works best when per-step matrix assembly and preconditioning take up most of the runtime. The inexact Newton-quantum method targets the early and intermediate Newton steps as a waterflood front moves across grid cells. At those steps, the first-order tangent model still carries noticeable Taylor truncation error, and the damping factor $\omega_k$ in Eq. (14) heavily clips the update anyway. Relaxing the linear tolerance there prevents wasted subspace restarts and circuit evaluations on trailing digits [30, 31]. Specifically, the approximate increment only needs to satisfy a residual bound set by a dynamic forcing term $\eta_k$:

$$\left\|\boldsymbol{J}^{(k)} \Delta \boldsymbol{u}^{(k)} + \boldsymbol{R}\left(\boldsymbol{u}^{(k)}\right)\right\|_2 \leq \eta_k \left\|\boldsymbol{R}\left(\boldsymbol{u}^{(k)}\right)\right\|_2, \;\; \eta_k \in [\eta_{\mathrm{min}}, \eta_{\mathrm{max}}]. \tag{15}$$

In the inexact Newton-quantum method, $\eta_k$ is updated dynamically using the second-type superlinearly convergent forcing term of Eisenstat and Walker [31] combined with an end-step safeguard against oversolving:

$$\eta_k^{\mathrm{EW}} = \gamma \left(\frac{\left\|\boldsymbol{R}\left(\boldsymbol{u}^{(k)}\right)\right\|_2}{\left\|\boldsymbol{R}\left(\boldsymbol{u}^{(k-1)}\right)\right\|_2}\right)^{\alpha_{\mathrm{ew}}}, \;\; \eta_k = \mathrm{clip}\left(\max\left(\eta_k^{\mathrm{EW}}, c_{\mathrm{ew}} \frac{\varepsilon_{\mathrm{rel}} \left\|\boldsymbol{R}\left(\boldsymbol{u}^{(0)}\right)\right\|_2}{\left\|\boldsymbol{R}\left(\boldsymbol{u}^{(k)}\right)\right\|_2}\right), \eta_{\mathrm{min}}, \eta_{\mathrm{max}}\right), \tag{16}$$

where the first Newton step starts at the upper bound $\eta_1 = \eta_{\mathrm{max}}$, and the parameters $\gamma \in (0,1)$, $\alpha_{\mathrm{ew}} \in$ $(1,2]$, and $c_{\mathrm{ew}} \in (0,1)$ govern the asymptotic convergence order and final-step stopping margin. Whenever the safeguard term $\gamma {\eta_{k-1}}^{\alpha_{\mathrm{ew}}}$ exceeds 0.1, the larger of this safeguard and $\eta_k^{\mathrm{EW}}$ is taken to prevent premature tolerance contraction. Through Eq. (14), the inexact Newton-quantum method maintains a relaxed $\eta_k$ during damped non-asymptotic steps to obtain a valid descent direction at low quantum cost, then tightens $\eta_k$ rapidly at order $\alpha_{\mathrm{ew}}$ once full step lengths resume near the root, preserving superlinear terminal accuracy.

## 3.2 Subspace Iterative Quantum Linear Solver

Let $\tilde{\boldsymbol{J}}^{(k)} \Delta \boldsymbol{u}^{(k)} = \tilde{\boldsymbol{b}}^{(k)}$ denote the row-equilibrated form of the linear system at Newton step $k$, and introduce a nonsingular sparse right preconditioner $\boldsymbol{M}_k \in \mathrm{R}^{N \times N}$. Encoding an $N$-dimensional full-space solution vector directly in a quantum register would require $\lceil \log_2 N \rceil$ working qubits and a Pauli tensor-product decomposition of a dynamically changing nonsymmetric sparse matrix into an enormous number of terms, far beyond the capacity of near-term QRAM-free quantum processors [46, 59]. Both quantum methods therefore adopt a two-level operator-projection decoupling architecture [59, 60]. Given $n_q$ available working qubits, we set the per-cycle reduced subspace dimension to $m = 2^{n_q} \ll N$. The classical processor executes high-dimensional sparse matrix-vector products and preconditioner back-substitutions, while the $n_q$-qubit quantum processor iteratively solves the reduced $m \times m$ dense subproblem.

At outer restart cycle $s$, let $\Delta \boldsymbol{u}^{(k,s)}$ be the current full-space increment with residual $\boldsymbol{r}^{(s)} = \tilde{\boldsymbol{b}}^{(k)} - \tilde{\boldsymbol{J}}^{(k)} \Delta \boldsymbol{u}^{(k,s)}$. Starting from the unit vector $\boldsymbol{v}_1 = \boldsymbol{r}^{(s)} / \left\| \boldsymbol{r}^{(s)} \right\|_2$, we run $m$ steps of Gram-Schmidt Arnoldi orthogonalization on the right-preconditioned operator $\tilde{\boldsymbol{J}}^{(k)} \boldsymbol{M}_k^{-1}$ to build an orthonormal basis $\boldsymbol{V}_m \in \mathrm{R}^{N \times m}$ and an $(m+1) \times m$ upper Hessenberg matrix $\bar{\boldsymbol{H}}_m$. Because $\boldsymbol{V}_{m+1}$ is orthonormal, applying $m$ Givens plane rotations from the left to zero out the subdiagonal entries of $\bar{\boldsymbol{H}}_m$ turns the full-space minimal-residual problem into an $m$-dimensional upper-triangular dense linear system and a right-preconditioned prolongation step [21, 25]:

$$\tilde{\boldsymbol{J}}^{(k)} \boldsymbol{M}_k^{-1} \boldsymbol{V}_m = \boldsymbol{V}_{m+1} \bar{\boldsymbol{H}}_m \implies \boldsymbol{H}_m \boldsymbol{y} = \boldsymbol{\xi}_m, \;\; \Delta \boldsymbol{u}^{(k,s+1)} = \Delta \boldsymbol{u}^{(k,s)} + \boldsymbol{M}_k^{-1} \boldsymbol{V}_m \boldsymbol{y}, \tag{17}$$

where $\boldsymbol{H}_m \in \mathrm{R}^{m \times m}$ is the rotated upper-triangular reduced matrix, $\boldsymbol{\xi}_m \in \mathrm{R}^m$ contains the first $m$ components of the rotated right-hand side, and $\xi_{\mathrm{orth}}$ denotes the $m+1$-th orthogonal residual component. Right preconditioning keeps the subspace least-squares residual norm identical to the true Euclidean two-norm residual of the scaled system, avoiding convergence-criterion distortion caused by ill-conditioned left preconditioning. If the Arnoldi process satisfies the convergence criterion early at step $m_{\mathrm{eff}} < m$, the remaining diagonal entries are padded with ones so that the reduced system dimension always matches the Hilbert-space dimension $m = 2^{n_q}$ of the quantum register.

In the inner quantum stage, to solve the $m$-dimensional real-valued reduced system $\boldsymbol{H}_m \boldsymbol{y} = \boldsymbol{\xi}_m$, we construct an ancilla-free, $L_q$-layer hardware-efficient real-amplitude parameterized quantum circuit $\boldsymbol{U}(\boldsymbol{\theta})$ on $n_q$ working qubits. Alternating layers of single-qubit Y-axis real rotation gates $\mathrm{R_Y}$ and nearest-neighbor controlled-NOT entangling layers $\boldsymbol{U}_{\mathrm{CNOT}}$ prepare purely real candidate quantum states:

$$|\psi(\boldsymbol{\theta})\rangle = \boldsymbol{U}(\boldsymbol{\theta}) |0\rangle^{\otimes n_q} = \left[ \prod_{l=1}^{L_q} \left( \otimes_{q=1}^{n_q} \mathrm{R_Y}(\theta_{l,q}) \right) \boldsymbol{U}_{\mathrm{CNOT}} \right] \left( \otimes_{q=1}^{n_q} \mathrm{R_Y}(\theta_{0,q}) \right) |0\rangle^{\otimes n_q}. \tag{18}$$

Eq. (18) has $(L_q + 1) n_q$ real rotation parameters, confining the variational search to the $m$-dimensional real unit sphere. Shallow circuits and gate noise limit how much accuracy a single variational pass can reach, so we use multi-step orthogonal residual recursion in the inner loop [59, 60].

Let $\boldsymbol{y}^{(l)}$ be the reduced iterate at inner step $l$, with inner residual $\boldsymbol{s}^{(l)} = \boldsymbol{\xi}_m - \boldsymbol{H}_m \boldsymbol{y}^{(l)}$ initialized at $\boldsymbol{y}^{(0)} = \boldsymbol{0}$ and $\boldsymbol{s}^{(0)} = \boldsymbol{\xi}_m$. At each inner step, the quantum solver searches for the unit update direction best aligned with the current residual by minimizing an ancilla-free normalized Rayleigh-quotient projection loss [47, 59]:

$$L(\boldsymbol{\theta}) = 1 - \frac{\left| \left(\boldsymbol{s}^{(l)}\right)^{\mathrm{T}} \boldsymbol{H}_m |\psi(\boldsymbol{\theta})\rangle \right|^2}{\left\| \boldsymbol{s}^{(l)} \right\|_2{}^2 \left\| \boldsymbol{H}_m |\psi(\boldsymbol{\theta})\rangle \right\|_2{}^2}. \tag{19}$$

Under a mixed-state density operator $\boldsymbol{\rho}(\boldsymbol{\theta})$ subject to depolarizing gate noise, the numerator and denominator on the right-hand side of Eq. (19) generalize to the trace forms $\left(\boldsymbol{H}_m^{\mathrm{T}} \boldsymbol{s}^{(l)}\right)^{\mathrm{T}} \boldsymbol{\rho}(\boldsymbol{\theta}) \left(\boldsymbol{H}_m^{\mathrm{T}} \boldsymbol{s}^{(l)}\right)$ and $\left\| \boldsymbol{s}^{(l)} \right\|_2{}^2 \mathrm{tr}\left(\boldsymbol{H}_m^{\mathrm{T}} \boldsymbol{H}_m \boldsymbol{\rho}(\boldsymbol{\theta})\right)$, respectively. Once variational optimization yields optimal parameters $\boldsymbol{\theta}^*$ and state tomography reconstructs the classical unit direction vector $\widehat{\boldsymbol{d}}^{(l)}$, an exact one-dimensional line search based on residual orthogonality determines the optimal signed scalar step size $\zeta_l$ to update the reduced solution and residual:

$$\zeta_l = \frac{\left(\boldsymbol{s}^{(l)}\right)^{\mathrm{T}} \boldsymbol{H}_m \widehat{\boldsymbol{d}}^{(l)}}{\left\| \boldsymbol{H}_m \widehat{\boldsymbol{d}}^{(l)} \right\|_2{}^2}, \quad \boldsymbol{y}^{(l+1)} = \boldsymbol{y}^{(l)} + \zeta_l \widehat{\boldsymbol{d}}^{(l)}, \quad \boldsymbol{s}^{(l+1)} = \boldsymbol{s}^{(l)} - \zeta_l \boldsymbol{H}_m \widehat{\boldsymbol{d}}^{(l)}. \tag{20}$$

From Eqs. (19) and (20) and the norm preservation of Givens rotations, the inner residual contracts monotonically and splits orthogonally with the outer cycle residual:

$$\left\| \boldsymbol{s}^{(l+1)} \right\|_2 = \left\| \boldsymbol{s}^{(l)} \right\|_2 \sqrt{L(\boldsymbol{\theta}^*)}, \quad \left\| \boldsymbol{r}^{(s+1)} \right\|_2 = \sqrt{\left\| \boldsymbol{s}^{(l+1)} \right\|_2{}^2 + |\xi_{\mathrm{orth}}|^2}. \tag{21}$$

From Eq. (21), the inner residual norm decreases strictly whenever the single-step variational loss remains below 1. Subsequent inner orthogonal correction steps can therefore remove both gate noise and shallow-circuit approximation errors progressively.

We recover the classical real vector $\widehat{\boldsymbol{d}}^{(l)}$ from the prepared state $|\psi(\boldsymbol{\theta}^*)\rangle$ using a QRAM-free two-stage sparse state tomography scheme that separates amplitudes from signs [59, 61]. First, projective measurements in the computational $\mathrm{Z}$ basis estimate the probabilities $\hat{p}_u$ of each basis state $|u\rangle$, giving amplitudes $\sqrt{\hat{p}_u}$ and identifying the active nonzero support. Second, we build a random connected spanning tree over that active support and use single-qubit Pauli $\mathrm{X}, \mathrm{Y}, \mathrm{Z}$ classical shadow snapshots to estimate the signs of the symmetric edge operators $\boldsymbol{O}_{uv} = |u\rangle\langle v| + |v\rangle\langle u|$ in parallel. Fixing a positive sign at the largest-amplitude anchor node propagates the relative signs $\hat{\sigma}_u \in \{-1, +1\}$ across the tree, and multi-tree voting yields the final vector:

$$\hat{d}_u = \hat{\sigma}_u \sqrt{\hat{p}_u}, \quad \hat{\sigma}_u \hat{\sigma}_v = \mathrm{sgn}\left(\mathrm{Re}\,\mathrm{tr}(\widehat{\boldsymbol{\rho}} \boldsymbol{O}_{uv})\right). \tag{22}$$

Any global sign flip introduced by the anchor choice cancels out automatically in the signed step size $\zeta_l$ of Eq. (20). The internal architecture of the subspace iterative quantum linear solver is illustrated in Fig. 1, and its complete procedure is summarized in Algorithm 1.

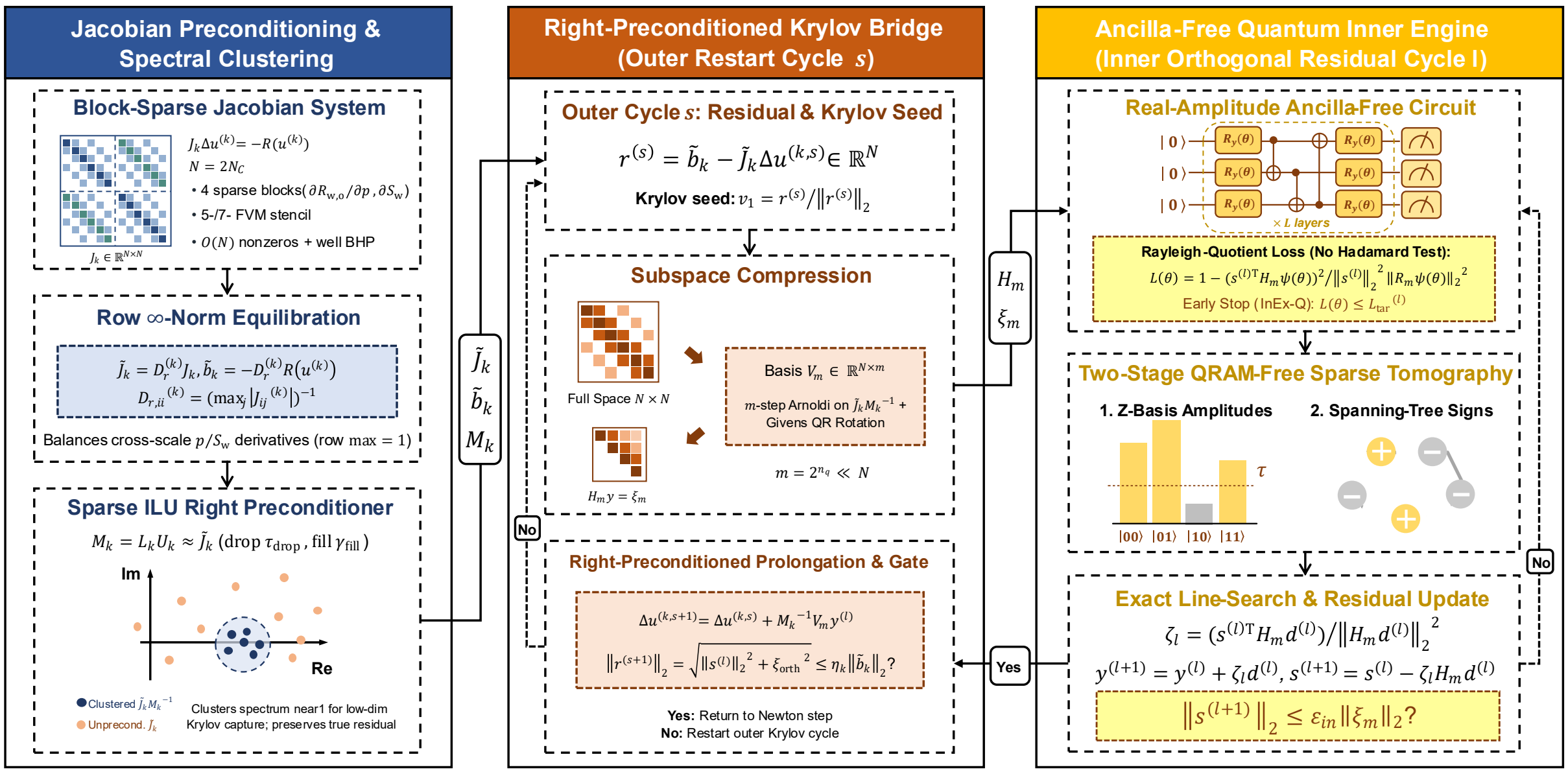

Fig. 1. Internal algorithmic architecture of the right-preconditioned subspace iterative quantum linear solver and QRAM-free spanning-tree sparse state tomography.

Algorithm 1. Subspace Iterative Quantum Linear Solver

**Input:** Scaled Jacobian $\tilde{\boldsymbol{J}}^{(k)}$, right-hand side $\tilde{\boldsymbol{b}}^{(k)}$, right preconditioner $\boldsymbol{M}_k$, working qubit count $n_q$, outer tolerance $\eta_k$, inner relative tolerance $\varepsilon_{\mathrm{in},k}$, max restarts $S_{\max}$, and max inner steps $L_{\max}$.

**Output:** Linear update vector $\Delta\boldsymbol{u}^{(k)}$.

1: Initialize increment $\Delta\boldsymbol{u}^{(k,0)} = \boldsymbol{0}$, initial full-space residual $\boldsymbol{r}^{(0)} = \tilde{\boldsymbol{b}}^{(k)}$, and restart counter $s = 0$

2: While $\left\|\boldsymbol{r}^{(s)}\right\|_2 > \eta_k \left\|\tilde{\boldsymbol{b}}^{(k)}\right\|_2$ and $s < S_{\max}$ do

3: Perform $m$ steps of Arnoldi orthogonalization and Givens rotations on $\tilde{\boldsymbol{J}}^{(k)} \boldsymbol{M}_k^{-1}$, extracting $\boldsymbol{V}_m$, $\boldsymbol{H}_m$, and $\boldsymbol{\xi}_m$ via Eq. (17)

4: Set inner threshold $\tau_{\mathrm{sub}} = \varepsilon_{\mathrm{in},k} \|\boldsymbol{\xi}_m\|_2$, initialize reduced solution $\boldsymbol{y}^{(0)} = \boldsymbol{0}$, reduced residual $\boldsymbol{s}^{(0)} = \boldsymbol{\xi}_m$, and inner counter $l = 0$

5: While $\left\|\boldsymbol{s}^{(l)}\right\|_2 > \tau_{\mathrm{sub}}$ and $l < L_{\max}$ do

6: Compute target loss bound $L_{\mathrm{tar}}^{(l)}$ and optimize the Rayleigh-quotient loss $L(\boldsymbol{\theta})$ of Eq. (19) on the $n_q$-qubit ansatz circuit Eq. (18)

7: Stop variational optimization once $L(\boldsymbol{\theta}) \leq L_{\mathrm{tar}}^{(l)}$, and reconstruct unit direction $\hat{\boldsymbol{d}}^{(l)}$ via sparse tomography Eq. (22)

8: Compute orthogonal step size $\zeta_l$ via Eq. (20), update $\boldsymbol{y}^{(l+1)}$ and $\boldsymbol{s}^{(l+1)}$, and set $l \leftarrow l + 1$

9: End inner loop, and update full-space increment via right-preconditioned prolongation $\Delta\boldsymbol{u}^{(k,s+1)} = \Delta\boldsymbol{u}^{(k,s)} + \boldsymbol{M}_k^{-1} \boldsymbol{V}_m \boldsymbol{y}^{(l)}$ in Eq. (17)

10: Compute updated residual $\boldsymbol{r}^{(s+1)} = \tilde{\boldsymbol{b}}^{(k)} - \tilde{\boldsymbol{J}}^{(k)} \Delta\boldsymbol{u}^{(k,s+1)}$ and set $s \leftarrow s + 1$

11: End outer loop and return $\Delta\boldsymbol{u}^{(k)} = \Delta\boldsymbol{u}^{(k,s)}$

## 3.3 Jacobian Preconditioning and Convergence Control

The fully implicit oil-water Jacobian $\boldsymbol{J}^{(k)}$ simultaneously contains slightly compressible pressure accumulation derivatives and nonlinear upwind mobility advection derivatives. Pressure derivatives scale with rock and fluid compressibilities, whereas saturation derivatives and high-permeability transmissibility entries span several orders of magnitude. Projecting an unscaled matrix directly onto a low-order $m = 2^{n_q}$-dimensional subspace causes large-norm rows to dominate orthogonal basis generation and degrades approximation of the pressure modes. After assembling the Newton linear system at each step in both quantum methods, we therefore left-multiply $\boldsymbol{J}^{(k)}$ and the negative residual vector by a diagonal row infinity-norm equilibration matrix $\boldsymbol{D}_r^{(k)}$:

$$\tilde{\boldsymbol{J}}^{(k)} = \boldsymbol{D}_r^{(k)} \boldsymbol{J}^{(k)}, \;\; \tilde{\boldsymbol{b}}^{(k)} = -\boldsymbol{D}_r^{(k)} \boldsymbol{R}\left(\boldsymbol{u}^{(k)}\right), \;\; D_{r,ii}^{(k)} = \left( \max\nolimits_{1 \le j \le N} \left| J_{ij}^{(k)} \right| \right)^{-1}. \tag{23}$$

After Eq. (23), every row of $\tilde{\boldsymbol{J}}^{(k)}$ has a maximum nonzero magnitude of 1, putting both conservation equations and high-contrast cells on a common dimensionless scale. We then build a sparse incomplete LU factorization $\boldsymbol{M}_k = \boldsymbol{L}_k \boldsymbol{U}_k \approx \tilde{\boldsymbol{J}}^{(k)}$ on $\tilde{\boldsymbol{J}}^{(k)}$ with drop threshold $\tau_{\text{drop}}$ and fill limit $\gamma_{\text{fill}}$ as the right preconditioner for Algorithm 1 [21, 27]. Dropping small fill-in entries below $\tau_{\text{drop}}$ keeps storage bounded for $\boldsymbol{M}_k$ and clusters the spectrum of $\tilde{\boldsymbol{J}}^{(k)} \boldsymbol{M}_k^{-1}$ near 1, so a few-qubit Krylov subspace captures the dominant residual modes quickly. Across consecutive Newton steps within a time step, the solver can reuse existing factors or refresh them adaptively based on saturation change and the prior restart count $s_{k-1}$.

Once the system is preconditioned, each quantum variant sets its inner training accuracy to match its Newton coupling rule. Ex-Q holds a fixed outer tolerance $\eta_k \equiv \eta_{\text{exact}}$ and keeps a tight constant inner relative tolerance to solve the subspace least-squares problem accurately. InEx-Q instead uses the Pythagorean split in Eq. (21): whenever the outer forcing term $\eta_k$ is loose during early or intermediate steps, the inner tolerance $\varepsilon_{\text{in},k}$ scales directly with $\eta_k$ via a factor $\beta_{\text{in}} \in (0,1)$:

$$\varepsilon_{\text{in},k} = \min\left( \varepsilon_{\text{in,max}}, \max\left( \varepsilon_{\text{in,min}}, \beta_{\text{in}} \eta_k \right) \right), \;\; \tau_{\text{sub}} = \varepsilon_{\text{in},k} \| \boldsymbol{\xi}_m \|_2, \tag{24}$$

where $\varepsilon_{\text{in,min}}$ and $\varepsilon_{\text{in,max}}$ bound the inner relative tolerance from below and above. Substituting the single-step contraction relation $\left\| \boldsymbol{s}^{(l+1)} \right\|_2 = \left\| \boldsymbol{s}^{(l)} \right\|_2 \sqrt{L(\boldsymbol{\theta})}$ from Eq. (21) into the stopping threshold $\tau_{\text{sub}}$ gives an analytical target-loss bound before each inner correction step:

$$L_{\text{tar}}^{(l)} = \chi \left( \frac{\tau_{\text{sub}}}{\left\| \boldsymbol{s}^{(l)} \right\|_2} \right)^2, \tag{25}$$

where $\chi \in (0,1)$ is a safety margin factor. Inside the variational loop, optimization stops as soon as $L(\boldsymbol{\theta}) \le L_{\text{tar}}^{(l)}$ and moves straight to Eq. (20), avoiding wasted circuit calls from fixed iteration caps. Right preconditioning and Givens rotations also concentrate the energy of $\boldsymbol{\xi}_m$ into its first entry, corresponding to the basis state $|0\rangle^{\otimes n_q}$, which the real-rotation ansatz Eq. (18) prepares exactly at $\boldsymbol{\theta} = \mathbf{0}$. Starting the first inner step from small zero-mean Gaussian angles $N(0, {\sigma_0}^2)$ puts the initial state inside a high-overlap basin and speeds up convergence. Fig. 2 and Algorithm 2 summarize the full hybrid time-marching loop.

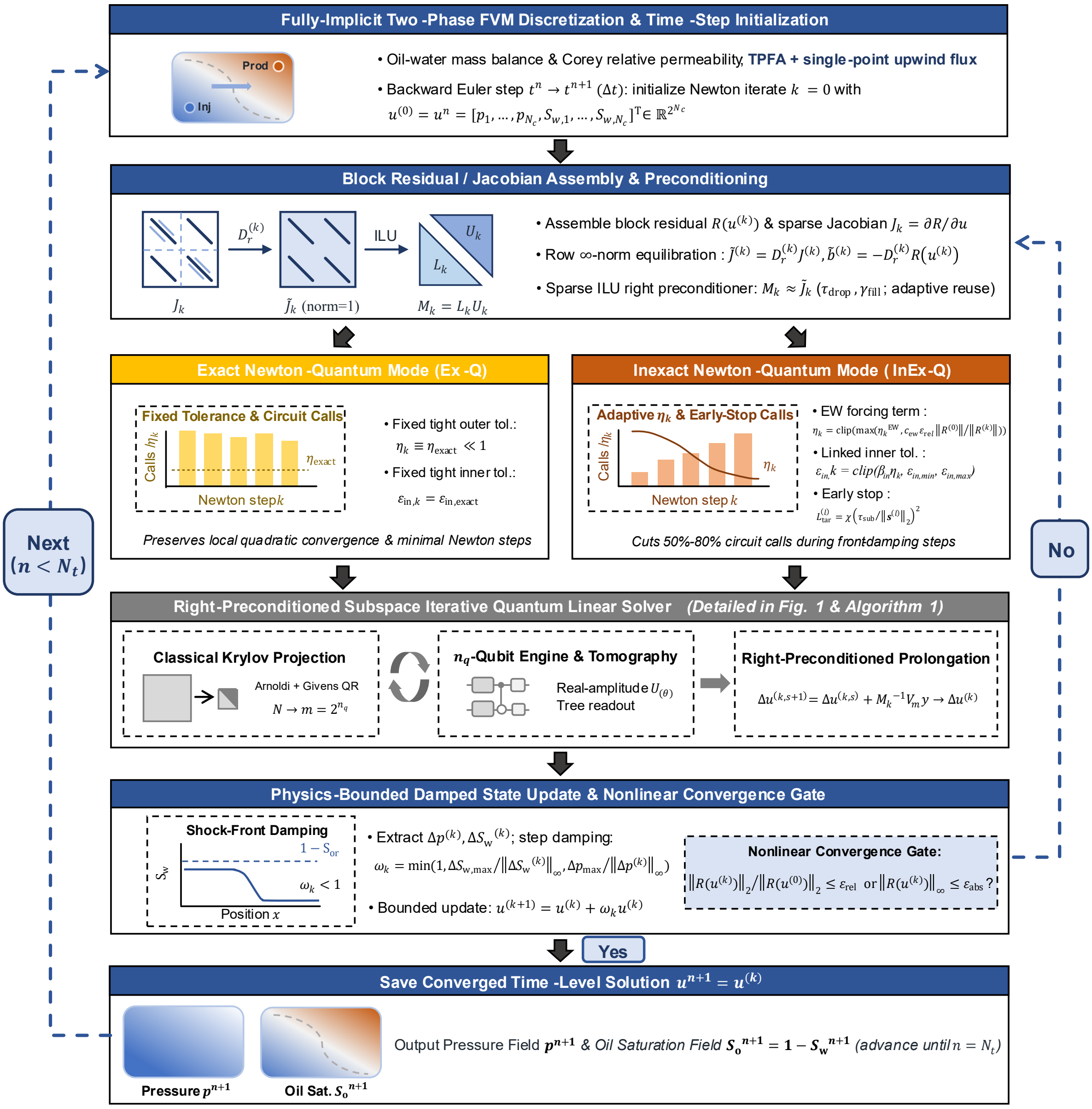

Fig. 2. Overall workflow of fully implicit oil-water two-phase reservoir simulation coupling exact and inexact Newton iterations with the quantum linear solver.

Algorithm 2. Hybrid Exact and Inexact Newton-Quantum Time-Marching Algorithm for Fully Implicit Two-Phase Reservoir Flow

**Input:** Initial reservoir state $\boldsymbol{u}^0 \in \mathrm{R}^N$, max time step $\Delta t$, total time steps $N_t$, nonlinear tolerances $\varepsilon_{\mathrm{rel}}, \varepsilon_{\mathrm{abs}}$, max Newton iterations $K_{\mathrm{max}}$, and working qubit count $n_q$.

**Output:** Pressure and oil saturation solutions $\{\boldsymbol{u}^n\}$ over all time levels.

1: For time step $n = 0,1, \ldots, N_t - 1$ do

2: Set initial guess from previous time level $\boldsymbol{u}^{(0)} = \boldsymbol{u}^n$, assemble initial residual $\boldsymbol{R}(\boldsymbol{u}^{(0)})$, and set Newton counter $k = 0$

3: While $\|\boldsymbol{R}(\boldsymbol{u}^{(k)})\|_2 > \varepsilon_{\mathrm{rel}} \|\boldsymbol{R}(\boldsymbol{u}^{(0)})\|_2$ and $\|\boldsymbol{R}(\boldsymbol{u}^{(k)})\|_\infty > \varepsilon_{\mathrm{abs}}$ and $k < K_{\mathrm{max}}$ do

4: Assemble fully implicit block residual $\boldsymbol{R}(\boldsymbol{u}^{(k)})$ and sparse Jacobian $\boldsymbol{J}^{(k)}$ via Eqs. (8) to (13) 5: Apply row infinity-norm equilibration via Eq. (23) to obtain $\tilde{\boldsymbol{J}}^{(k)}$ and $\tilde{\boldsymbol{b}}^{(k)}$, and construct or reuse sparse incomplete LU right preconditioner $\boldsymbol{M}_k$

6: In exact Newton-quantum mode set fixed tight tolerances $\eta_k = \eta_{\text{exact}}$ and $\varepsilon_{\text{in},k} = \varepsilon_{\text{in,exact}}$, and in inexact Newton-quantum mode update $\eta_k$ and $\varepsilon_{\text{in},k}$ dynamically via Eqs. (16) and (24)

7: Invoke Algorithm 1 to solve for $\Delta \boldsymbol{u}^{(k)}$, compute damping factor $\omega_k$ via Eq. (14), and update $\boldsymbol{u}^{(k+1)}$

8: Assemble updated residual $\boldsymbol{R}(\boldsymbol{u}^{(k+1)})$ and set $k \leftarrow k + 1$

9: If $k$ reaches $K_{\max}$ without convergence, declare step failure, roll back to $\boldsymbol{u}^n$, and halve the sub-step size $\Delta t_{\text{sub}} \leftarrow \Delta t_{\text{sub}}/2$ to advance in sub-steps until the current time step $\Delta t$ is completed

10: Save converged time-level solution $\boldsymbol{u}^{n+1} = \boldsymbol{u}^{(k)}$ and output oil saturation field from $S_o = 1 - S_w$

Note that $\Delta t$ in Algorithm 2 denotes the maximum allowable time step selected for each test case. In general strongly heterogeneous large-step simulations, if the Newton iteration count reaches $K_{\max}$ without convergence, Step 9 rolls back and halves the sub-step size until the full time step is completed before advancing to the next step. Across all two-dimensional and three-dimensional SPE 10 submodel cases in Section 4, however, the physics-bounded damping in Eq. (14) and moderate single-step pore-volume injection ratios allow every time step at $\Delta t = 1.0\ \text{d}$ to converge directly with $k \ll K_{\max}$. In the three-dimensional case with $K_{\max} = 100$, the maximum Newton iteration count in any single step among all 100 steps never exceeds 16, so no time-step cutting is triggered during any simulation.

# 4 Numerical Examples

Multidimensional nonlinear oil-water two-phase flow problems generally do not admit closed-form analytical solutions. Since our focus is solver performance on the discretized nonlinear systems, we compare four solvers under the exact same fully implicit FVM discretization: a classical sparse LU direct solver (LU), exact Newton with right-preconditioned restarted GMRES (GM), the exact Newton-quantum method (Ex-Q), and the inexact Newton-quantum method (InEx-Q). LU, GM, and Ex-Q use the same fixed tight outer linear tolerance. GM, Ex-Q, and InEx-Q also share the same row infinity-norm equilibration and threshold-controlled sparse ILU right preconditioning. To measure agreement between two final-time discrete fields $\boldsymbol{w}^{(\text{A})}$ and $\boldsymbol{w}^{(\text{B})}$, we compute the full-field relative $L_2$ deviation $\delta_{L_2}$ and maximum pointwise absolute deviation $\delta_\infty$ along the chain GM vs. LU, Ex-Q vs. GM, and InEx-Q vs. Ex-Q:

$$\delta_{L_2}\left(\boldsymbol{w}^{(\text{A})}, \boldsymbol{w}^{(\text{B})}\right) = \frac{\left\|\boldsymbol{w}^{(\text{A})} - \boldsymbol{w}^{(\text{B})}\right\|_2}{\left\|\boldsymbol{w}^{(\text{B})}\right\|_2}, \quad \delta_\infty\left(\boldsymbol{w}^{(\text{A})}, \boldsymbol{w}^{(\text{B})}\right) = \left\|\boldsymbol{w}^{(\text{A})} - \boldsymbol{w}^{(\text{B})}\right\|_\infty. \tag{26}$$

All classical quantum-circuit simulations run on a real-amplitude statevector and analytical adjoint backend with BFGS. It matches PennyLane's statevector simulator to machine precision without framework dispatch overhead.

## 4.1 Case 1

This case considers constant-pressure boundary-driven waterflooding without internal wells, setting $\boldsymbol{K} = K\boldsymbol{I}$ and $q_w = q_o = 0$ in Eq. (1). The rectangular reservoir domain $\Omega = [0, L_x] \times [0, L_y]$ has dimensions $L_x$ = 100.0 m, $L_y$ = 50.0 m, thickness $L_z$ = 10.0 m, and absolute permeability $K$ = 320.0 mD. The compressibilities of rock, water, and oil are $1.00 \times 10^{-4}$ $\text{MPa}^{-1}$, $4.50 \times 10^{-4}$ $\text{MPa}^{-1}$, and $1.50 \times 10^{-3}$ $MPa^{-1}$. Water and oil viscosities are 1.0 mPa·s and 3.0 mPa·s. Both irreducible water saturation and residual oil saturation equal 0.20, endpoint relative permeabilities for water and oil are 0.80 and 1.00, and both Corey exponents equal 2.0. The top and bottom boundaries are closed no-flow boundaries. The left boundary imposes constant injection pressure $p_{\text{in}}$ = 10.0 MPa and constant water saturation $S_{\text{w,in}}$ = 0.80, corresponding to an inlet residual oil saturation of 0.20, while the right boundary maintains constant pressure $p_{\text{out}}$ = 5.0 MPa with free outflow:

$$p(0,y,t) = p_{\text{in}},\; S_w(0,y,t) = S_{\text{w,in}},\; p(L_x,y,t) = p_{\text{out}},\; \left.\frac{\partial p}{\partial y}\right|_{y=0,L_y} = 0. \tag{27}$$

Both the initial pressure and reference pressure are set to 5.0 MPa, initial water saturation equals the irreducible water saturation of 0.20 so that initial oil saturation is $S_o$ = 0.80 everywhere, and reference porosity is $\phi_0$ = 0.20. The simulation advances for 10 steps with time step $\Delta t$ = 1.0 d to 10.0 d, while the spatial grid is refined successively from 32 × 16 to 256 × 128, yielding matrix dimensions $N$ of $2^{10}$, $2^{12}$, $2^{14}$, and $2^{16}$.

Table 1 lists the chain deviations across matrix sizes for all four solvers. Figs. 3 to 5 show the two-dimensional oil saturation distribution, pressure distribution, and centerline profiles at the end of simulation along $y = L_y/2$ at 1.0 d, 4.0 d, 7.0 d, and 10.0 d for $N = 2^{16}$. Under the 5.0 MPa left-to-right pressure drop, injected water displaces oil uniformly and forms a sharp Buckley-Leverett shock front (Figs. 3 and 5(a)). Behind the front, oil saturation falls toward the residual value of 0.20 while water saturation approaches the inlet value of 0.80; by 10.0 d, the front reaches 64.65 m. Because total mobility drops inside the two-phase zone, the pressure profiles in Figs. 4 and 5(b) show a distinct slope break at the front. From $2^{10}$ to $2^{16}$, all four solvers produce visually indistinguishable two-dimensional fields and centerline curves. Between Ex-Q and exact restarted GMRES, relative oil saturation and pressure deviations stay at $10^{-12}$ to $10^{-11}$ for $2^{10}$ through $2^{14}$, and reach $9.11 \times 10^{-8}$ and $2.16 \times 10^{-9}$ at $2^{16}$. The relative oil saturation difference between InEx-Q and Ex-Q remains between $5.08 \times 10^{-8}$ and $1.96 \times 10^{-5}$.

Tables 2 and 3 compare resource usage across the two quantum solvers and the classical baselines. As the matrix dimension grows from $2^{10}$ to $2^{16}$, the Jacobian condition number rises to $9.41 \times 10^4$. Pivoting fill-in increases the sparse LU factor nonzeros by 242.2 times to 7,944,074; peak memory reaches 98.14 MB, and linear solve time climbs to 426.417 s. With sparse ILU right preconditioning, both quantum methods and classical restarted GMRES keep factor nonzeros at 5,116,457 at $2^{16}$ and cut peak memory by 30.7%. At $N = 2^{16}$, both quantum solvers run far faster than sparse direct LU. Using the real-amplitude analytical adjoint state-vector backend, which matches PennyLane to machine precision, InEx-Q completes the linear solves in 115.703 s (a 3.69× speedup over LU). Even with 0.217 s spent on CPU circuit simulation, its total runtime is nearly identical to pure classical exact GMRES at 115.379 s, while its classical subspace projection time drops to 6.789 s, about one-third that of GMRES. Ex-Q finishes in 118.381 s (3.60× faster than LU) and matches classical exact GMRES in outer Newton steps and subspace restarts.

Looking at the iteration counts of Ex-Q and InEx-Q shows how oversolving is avoided during waterflood front damping. At $N = 2^{16}$, Ex-Q takes 208 Newton iterations, 359 subspace restarts, and 4,185 quantum circuit calls. On fine grids, the waterflood front crosses more cells in a single time step, so the nonconvex fractional flow inflection point triggers strong damping via Eq. (14) throughout early and intermediate Newton steps. Once an update is damped, extra restarts spent refining trailing linear digits under a fixed tight tolerance do not lower the outer nonlinear iteration count. By pairing dynamic forcing terms with target-loss early stopping, InEx-Q finds a valid descent direction on damped steps in one restart and one early-stopped variational correction. Across all four grid levels, it holds a 1:1:1 ratio among Newton steps, restarts, and inner correction steps. At $2^{16}$, InEx-Q cuts outer restarts by 36.2%, quantum circuit calls by 67.8%, and CPU quantum simulation time by 68.1% relative to Ex-Q, averaging 5.88 shallow circuit calls per Newton step.

To test numerical stability and circuit scaling as the reduced subspace grows, we fix all physical, preconditioning, and inexact Newton settings at the largest Case 1 grid with $N = 2^{16}$ and run InEx-Q with $n_q = 2, 3, 4$, and 5 working qubits, as summarized in Table 4. Going from 2 to 5 qubits expands the reduced subspace dimension eightfold, while the trainable parameter count $N_\theta = (L_q + 1)n_q$ of the real-amplitude ansatz grows modestly from 6 to 30. Because a larger subspace captures more spectral information per Krylov cycle, outer Newton steps and restarts drop together from 229 to 221 while keeping a strict 1:1 ratio across all qubit counts. Inner orthogonal correction steps stay within 223 to 226, indicating that zero-neighborhood Gaussian initialization and target-loss early stopping avoid optimization stagnation on larger variational manifolds. Total circuit calls increase by only 57.3% over this eightfold subspace expansion; even at $n_q = 5$, they remain 49.4% below the 4,185 calls used by 2-qubit Ex-Q. Across all qubit counts, relative $L_2$ deviations from sparse LU stay between $10^{-6}$ and $10^{-5}$ for oil saturation and between $10^{-8}$ and $10^{-6}$ for pressure, with oil saturation errors at $n_q = 4$ and $n_q = 5$ dropping to $1.03 \times 10^{-6}$ and $3.97 \times 10^{-6}$. Overall, InEx-Q maintains stable accuracy and favorable circuit scaling as qubit count increases.

Table 1. Progressive chain full-field deviations at the final time across matrix dimensions $N$ in Case 1.

| Matrix dim. $N$ | Cond. num. $\kappa_1$ | $\delta_{L_2}(S_o)$ (GM vs LU) | $\delta_{L_2}(S_o)$ (Ex-Q vs GM) | $\delta_{L_2}(S_o)$ (InEx-Q vs Ex-Q) | $\delta_{L_2}(p)$ (GM vs LU) | $\delta_{L_2}(p)$ (Ex-Q vs GM) | $\delta_{L_2}(p)$ (InEx-Q vs Ex-Q) |
| --- | --- | --- | --- | --- | --- | --- | --- |
| $2^{10}$ | $1.45 \times 10^{3}$ | $4.18 \times 10^{-11}$ | $6.09 \times 10^{-12}$ | $2.28 \times 10^{-7}$ | $2.87 \times 10^{-12}$ | $2.31 \times 10^{-13}$ | $6.15 \times 10^{-9}$ |
| $2^{12}$ | $5.84 \times 10^{3}$ | $1.74 \times 10^{-11}$ | $2.40 \times 10^{-11}$ | $5.08 \times 10^{-8}$ | $1.03 \times 10^{-12}$ | $1.64 \times 10^{-12}$ | $3.88 \times 10^{-9}$ |
| $2^{14}$ | $2.48 \times 10^{4}$ | $2.18 \times 10^{-11}$ | $7.65 \times 10^{-12}$ | $2.16 \times 10^{-7}$ | $1.63 \times 10^{-12}$ | $3.89 \times 10^{-13}$ | $2.00 \times 10^{-8}$ |
| $2^{16}$ | $9.41 \times 10^{4}$ | $1.05 \times 10^{-7}$ | $9.11 \times 10^{-8}$ | $1.96 \times 10^{-5}$ | $3.49 \times 10^{-9}$ | $2.16 \times 10^{-9}$ | $1.73 \times 10^{-6}$ |

Table 2. Iteration counts, circuit resources, and peak memory across matrix dimensions $N$ in Case 1.

| Matrix dim. $N$ | Newton steps (LU / GM / Ex-Q / InEx-Q) | Restarts (GM / Ex-Q / InEx-Q) | Inner steps (Ex-Q / InEx-Q) | Circuit calls (Ex-Q / InEx-Q) | Factor nnz (LU / ILU) | Peak memory (MB) (LU / GM / Ex-Q / InEx-Q) |
| --- | --- | --- | --- | --- | --- | --- |
| $2^{10}$ | 50 / 50 / 50 / 51 | 50 / 50 / 51 | 50 / 51 | 463 / 287 | 32803 / 34546 | 0.48 / 0.54 / 0.55 / 0.56 |
| $2^{12}$ | 67 / 67 / 67 / 69 | 67 / 67 / 69 | 69 / 69 | 626 / 400 | 194459 / 193222 | 2.64 / 2.85 / 2.82 / 2.85 |
| $2^{14}$ | 103 / 104 / 104 / 108 | 104 / 104 / 108 | 111 / 108 | 1007 / 624 | 1201449 / 1020503 | 15.41 / 14.13 / 14.64 / 14.25 |
| $2^{16}$ | 207 / 209 / 208 / 229 | 360 / 359 / 229 | 394 / 229 | 4185 / 1346 | 7944074 / 5116457 | 98.14 / 68.04 / 68.48 / 68.80 |

Table 3. Breakdown and total linear solve runtimes across matrix dimensions $N$ in Case 1.

| Matrix dim. $N$ | ILU precond. (s) (GM / Ex-Q / InEx-Q) | Classical subspace (s) (GM / Ex-Q / InEx-Q) | CPU quantum sim. (s) (Ex-Q / InEx-Q) | Total linear solve (s) (LU / GM / Ex-Q / InEx-Q) |
| --- | --- | --- | --- | --- |
| $2^{10}$ | 0.099 / 0.101 / 0.107 | 0.030 / 0.031 / 0.024 | 0.062 / 0.035 | 0.081 / 0.129 / 0.194 / 0.166 |
| $2^{12}$ | 0.670 / 0.659 / 0.653 | 0.199 / 0.198 / 0.095 | 0.089 / 0.056 | 0.495 / 0.869 / 0.946 / 0.804 |
| $2^{14}$ | 5.689 / 6.045 / 6.566 | 2.092 / 2.230 / 1.063 | 0.146 / 0.091 | 9.842 / 7.780 / 8.421 / 7.720 |
| $2^{16}$ | 96.267 / 98.268 / 108.697 | 19.112 / 19.432 / 6.789 | 0.681 / 0.217 | 426.417 / 115.379 / 118.381 / 115.703 |

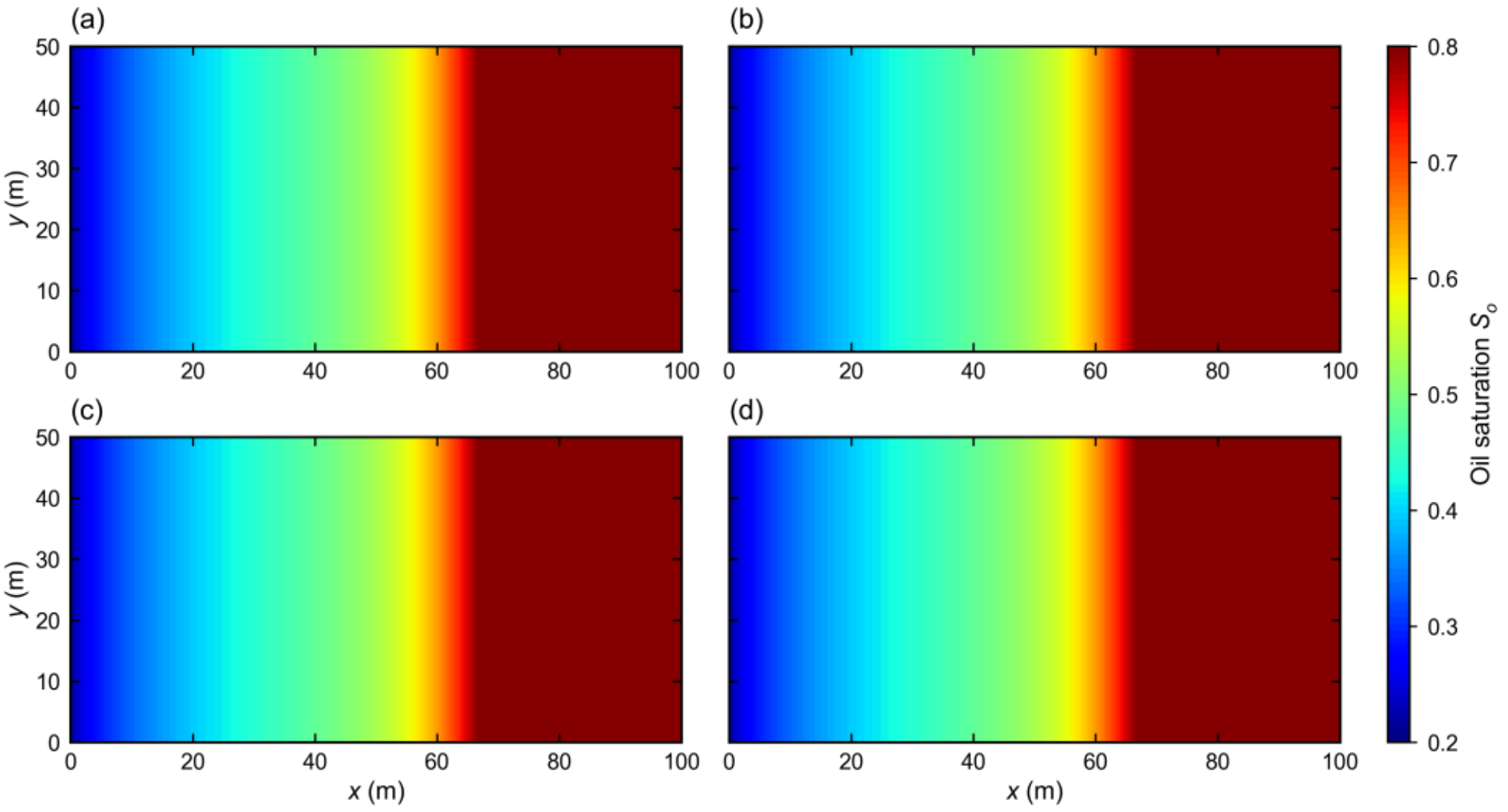

Fig. 3. Comparison of two-dimensional oil saturation distributions at the end of simulation in Case 1 at $N = 2^{16}$: (a) LU, (b) GM, (c) Ex-Q, and (d) InEx-Q.

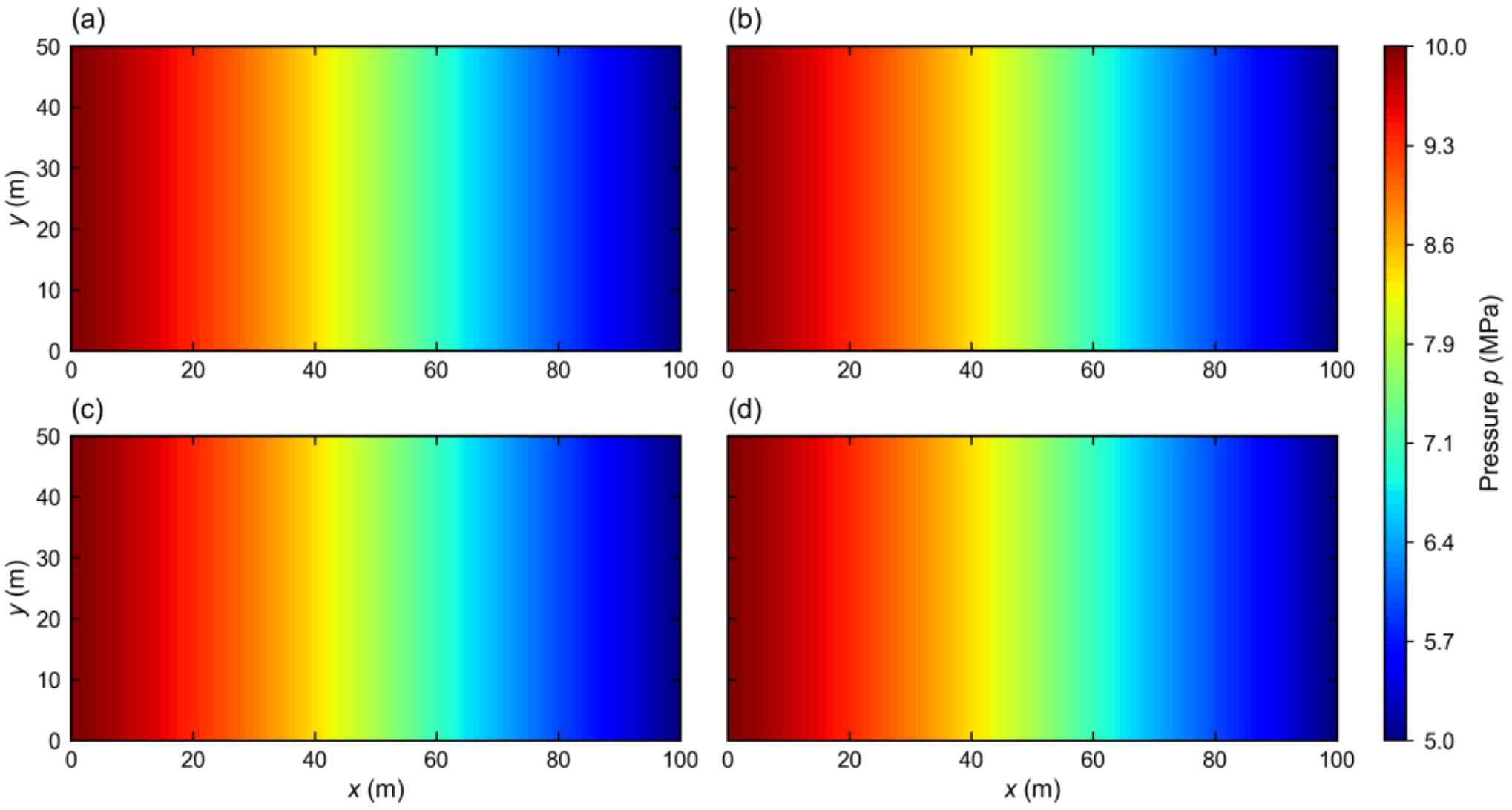

Fig. 4. Comparison of two-dimensional pressure distributions at the end of simulation in Case 1 at $N = 2^{16}$: (a) LU, (b) GM, (c) Ex-Q, and (d) InEx-Q.

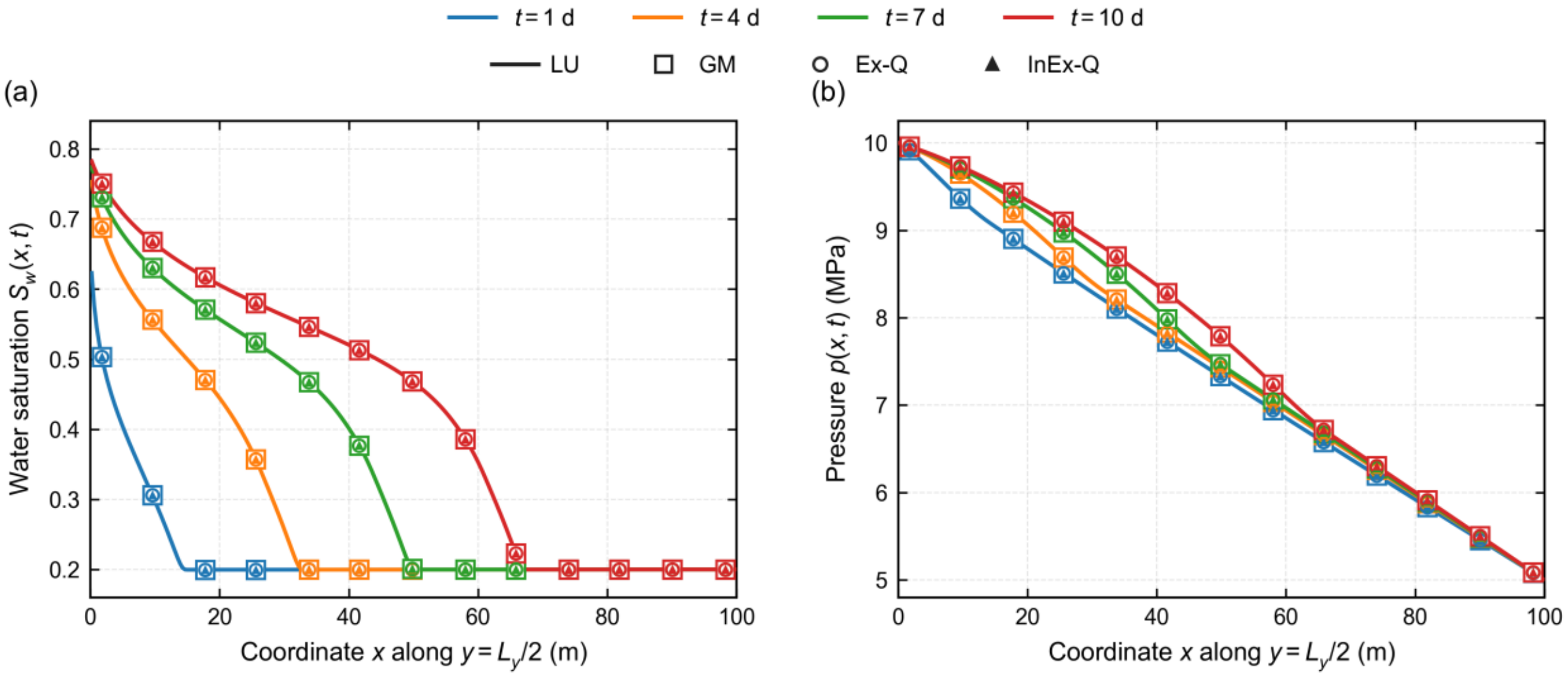

Fig. 5. Dynamic profiles along the horizontal centerline $y = L_y/2$ at four characteristic times in Case 1 at $N = 2^{16}$: (a) water saturation profile and (b) pressure profile.

Table 4. Iteration cost and accuracy of InEx-Q across working qubit counts $n_q$ at $N = 2^{16}$ in Case 1.

| $n_q$ | Layers / Params ($L_q$ / $N_\theta$) | Newton steps | Outer restarts | Inner steps | Circuit calls (per NR) | $\delta_{L_2}(S_o)$ (vs LU) | $\delta_{L_2}(p)$ (vs LU) |
|---|---|---|---|---|---|---|---|
| 2 | 2 / 6 | 229 | 229 | 229 | 1346 (5.88) | $1.96 \times 10^{-5}$ | $1.73 \times 10^{-6}$ |
| 3 | 3 / 12 | 223 | 223 | 223 | 1522 (6.83) | $3.23 \times 10^{-5}$ | $2.85 \times 10^{-6}$ |
| 4 | 4 / 20 | 223 | 223 | 226 | 1792 (8.04) | $1.03 \times 10^{-6}$ | $9.04 \times 10^{-8}$ |
| 5 | 5 / 30 | 221 | 221 | 226 | 2117 (9.58) | $3.97 \times 10^{-6}$ | $3.52 \times 10^{-7}$ |

## 4.2 Case 2

This case evaluates the four solvers in a closed reservoir with diagonal injection and production wells when strong permeability heterogeneity degrades the Jacobian spectral condition number. Domain geometry and rock-fluid properties match Section 4.1, and all four outer boundaries $\partial\Omega$ are closed no-flow boundaries. An injector with a constant water rate of 180.0 $m^3$/d is placed in the lower-left corner, and a producer with an equal constant total liquid rate of 180.0 $m^3$/d is placed symmetrically in the upper-right corner. Both initial pressure and reference pressure equal 12.0 MPa, initial water saturation is 0.20, giving initial oil saturation $S_o = 0.80$, and the simulation runs for 15 steps with $\Delta t = 1.0$ d to 15.0 d across matrix dimensions $N$ of $2^{10}$, $2^{12}$, $2^{14}$, and $2^{16}$. Two permeability configurations are compared. In the homogeneous case, permeability is constant at $K = 320.0$ mD everywhere. In the heterogeneous case, an anisotropic zero-mean, unit-variance Gaussian random field $G(x, y)$ on the $256 \times 128$ reference grid generates a channelized log-normal permeability field with geometric mean $K_g = 320.0$ mD and log standard deviation $\sigma_{\ln K} = 1.65$. Permeability spans from 4.76 mD to 10,637.66 mD, representing a contrast ratio of 2,233.52, and is upscaled to the three coarser grids via block geometric averaging over each coarse cell $B_{I,J}$ so that all grid levels preserve the same geometric mean conductivity as the homogeneous baseline:

$$K_{\text{fine}}(x,y) = K_g \exp\left(\sigma_{\ln K} G(x,y)\right), \;\; K_{I,J}^{(c)} = \left(\prod_{(i,j)\in B_{I,J}} K_{i,j}^{(f)}\right)^{1/|B_{I,J}|}. \tag{28}$$

Tables 5 to 7 and Figs. 6 and 7 give the homogeneous results, Tables 8 to 10 and Figs. 8 to 10 give the heterogeneous results, and Fig. 11 compares water saturation along the lower-left to upper-right diagonal at 3.0 d, 7.0 d, 11.0 d, and 15.0 d. In the homogeneous reservoir (Figs. 6 and 11(a)), injected water spreads as a smooth radial fan from the lower-left corner, sweeping 76.21% of the domain by 15.0 d with a single smooth front and a final inter-well pressure drop of 7.32 MPa. In the channelized heterogeneous field (Figs. 8 and 9), water fingers quickly through high-permeability streaks and bypasses the tight central zone, leaving unswept oil pockets in the interior. Areal sweep efficiency drops to 61.34% at 15.0 d, and the inter-well pressure drop falls to 3.90 MPa. Correspondingly, the diagonal saturation profile in Fig. 11(b) develops multiple steps, and between 11.0 d and 15.0 d water bypasses the downstream tight segment to break through early at the upper-right producer. Under both uniform radial flow and severe channeling, Tables 5 and 8 show that Ex-Q agrees with classical exact GMRES to within $3.54 \times 10^{-13}$ to $8.66 \times 10^{-11}$ in relative oil saturation, while InEx-Q stays within $1.25 \times 10^{-9}$ to $1.46 \times 10^{-8}$ of Ex-Q across all grids.

Tables 6, 7, 9, and 10 show why InEx-Q pays off most when permeability heterogeneity degrades the condition number. In the homogeneous case, both quantum methods already beat sparse direct LU in runtime at $N = 2^{14}$. At $2^{16}$, they reduce peak memory by 33.3% to 33.7% and run 4.61× (InEx-Q) and 4.58× (Ex-Q) faster than LU, while InEx-Q cuts outer restarts in half and reduces quantum circuit calls by 61.1%. Switching to the heterogeneous case at $2^{16}$, sharp transmissibility contrasts between high-permeability channels and tight barriers raise the Jacobian condition number 34.4-fold over the homogeneous baseline, to $6.14 \times 10^{7}$. Single-level incomplete factorization leaves isolated small eigenvalues near zero. Under a fixed tight linear threshold, outer subspace restarts for classical exact GMRES and Ex-Q therefore double to 1,468 and 1,499 across 355 to 356 Newton steps. Classical subspace projection time in GMRES climbs to 96.832 s, and Ex-Q raises its average inner correction steps per cycle to 2.88, needing 150,872 quantum circuit calls to keep $10^{-11}$ tangent accuracy.

InEx-Q avoids this ill-conditioned spectral tail bottleneck and cuts both iterations and runtime sharply. Those isolated small eigenvalues mainly slow the final tail convergence toward a tight linear tolerance; they barely affect the main descent direction during damped early and intermediate channeling steps. With adaptive inner-outer tolerances and target-loss early stopping, InEx-Q stops before wasting work on that tail. On the $2^{16}$ heterogeneous grid, it takes 377 Newton steps and only 531 outer subspace restarts, a reduction of 63.8% compared with exact GMRES and 64.6% compared with Ex-Q. Classical subspace runtime falls to 27.861 s, under 28.8% of exact GMRES. Quantum circuit calls drop by 80.1% relative to Ex-Q to 30,016, lowering total linear solve time to 274.825 s. Even under classical CPU state-vector simulation, InEx-Q runs 4.45× faster than sparse LU, 1.27× faster than Ex-Q at 350.044 s, and faster than exact GMRES at 320.122 s, while saving 32.9% of peak memory.

Table 5. Progressive chain full-field deviations at the final time across matrix dimensions $N$ for the homogeneous Case 2.

| Matrix dim. $N$ | Cond. num. $\kappa_1$ | $\delta_{L_2}(S_o)$ (GM vs LU) | $\delta_{L_2}(S_o)$ (Ex-Q vs GM) | $\delta_{L_2}(S_o)$ (InEx-Q vs Ex-Q) | $\delta_{L_2}(p)$ (GM vs LU) | $\delta_{L_2}(p)$ (Ex-Q vs GM) | $\delta_{L_2}(p)$ (InEx-Q vs Ex-Q) |
| --- | --- | --- | --- | --- | --- | --- | --- |
| $2^{10}$ | $2.79 \times 10^{4}$ | $7.50 \times 10^{-12}$ | $4.30 \times 10^{-13}$ | $9.29 \times 10^{-9}$ | $7.28 \times 10^{-11}$ | $2.81 \times 10^{-11}$ | $1.81 \times 10^{-7}$ |
| $2^{12}$ | $1.12 \times 10^{5}$ | $1.88 \times 10^{-12}$ | $2.44 \times 10^{-12}$ | $1.46 \times 10^{-8}$ | $8.85 \times 10^{-11}$ | $2.88 \times 10^{-11}$ | $6.40 \times 10^{-7}$ |
| $2^{14}$ | $4.47 \times 10^{5}$ | $1.16 \times 10^{-11}$ | $3.54 \times 10^{-13}$ | $2.57 \times 10^{-9}$ | $2.39 \times 10^{-10}$ | $5.89 \times 10^{-12}$ | $5.83 \times 10^{-8}$ |
| $2^{16}$ | $1.79 \times 10^{6}$ | $3.18 \times 10^{-11}$ | $8.66 \times 10^{-11}$ | $4.88 \times 10^{-9}$ | $2.78 \times 10^{-9}$ | $3.96 \times 10^{-9}$ | $4.46 \times 10^{-7}$ |

Table 6. Iteration counts, circuit resources, and peak memory across matrix dimensions $N$ for the homogeneous Case 2.

| Matrix dim. $N$ | Newton steps (LU / GM / Ex-Q / InEx-Q) | Restarts (GM / Ex-Q / InEx-Q) | Inner steps (Ex-Q / InEx-Q) | Circuit calls (Ex-Q / InEx-Q) | Factor nnz (LU / ILU) | Peak memory (MB) (LU / GM / Ex-Q / InEx-Q) |
| --- | --- | --- | --- | --- | --- | --- |
| $2^{10}$ | 76 / 76 / 76 / 78 | 76 / 76 / 78 | 78 / 78 | 726 / 451 | 45469 / 42071 | 0.65 / 0.65 / 0.65 / 0.65 |
| $2^{12}$ | 110 / 110 / 110 / 113 | 110 / 110 / 113 | 116 / 113 | 1193 / 651 | 302644 / 247066 | 3.97 / 3.52 / 3.52 / 3.52 |
| $2^{14}$ | 172 / 172 / 172 / 183 | 248 / 248 / 183 | 270 / 184 | 3708 / 1255 | 1766235 / 1275061 | 22.24 / 17.37 / 17.38 / 17.38 |
| $2^{16}$ | 311 / 312 / 311 / 327 | 747 / 748 / 376 | 1152 / 740 | 31901 / 12407 | 10027237 / 6188120 | 122.83 / 81.39 / 81.39 / 81.94 |

Table 7. Breakdown and total linear solve runtimes across matrix dimensions $N$ for the homogeneous Case 2.

| Matrix dim. $N$ | ILU precond. (s) (GM / Ex-Q / InEx-Q) | Classical subspace (s) (GM / Ex-Q / InEx-Q) | CPU quantum sim. (s) (Ex-Q / InEx-Q) | Total linear solve (s) (LU / GM / Ex-Q / InEx-Q) |
| --- | --- | --- | --- | --- |
| $2^{10}$ | 0.189 / 0.184 / 0.188 | 0.062 / 0.061 / 0.039 | 0.093 / 0.056 | 0.156 / 0.250 / 0.338 / 0.283 |
| $2^{12}$ | 1.384 / 1.361 / 1.386 | 0.401 / 0.409 / 0.190 | 0.165 / 0.087 | 1.060 / 1.786 / 1.935 / 1.663 |
| $2^{14}$ | 13.264 / 13.339 / 15.621 | 5.005 / 5.162 / 2.186 | 0.556 / 0.207 | 44.556 / 18.270 / 19.057 / 18.014 |
| $2^{16}$ | 217.273 / 218.716 / 250.878 | 48.781 / 49.215 / 17.982 | 4.967 / 2.488 | 1250.491 / 266.054 / 272.898 / 271.348 |

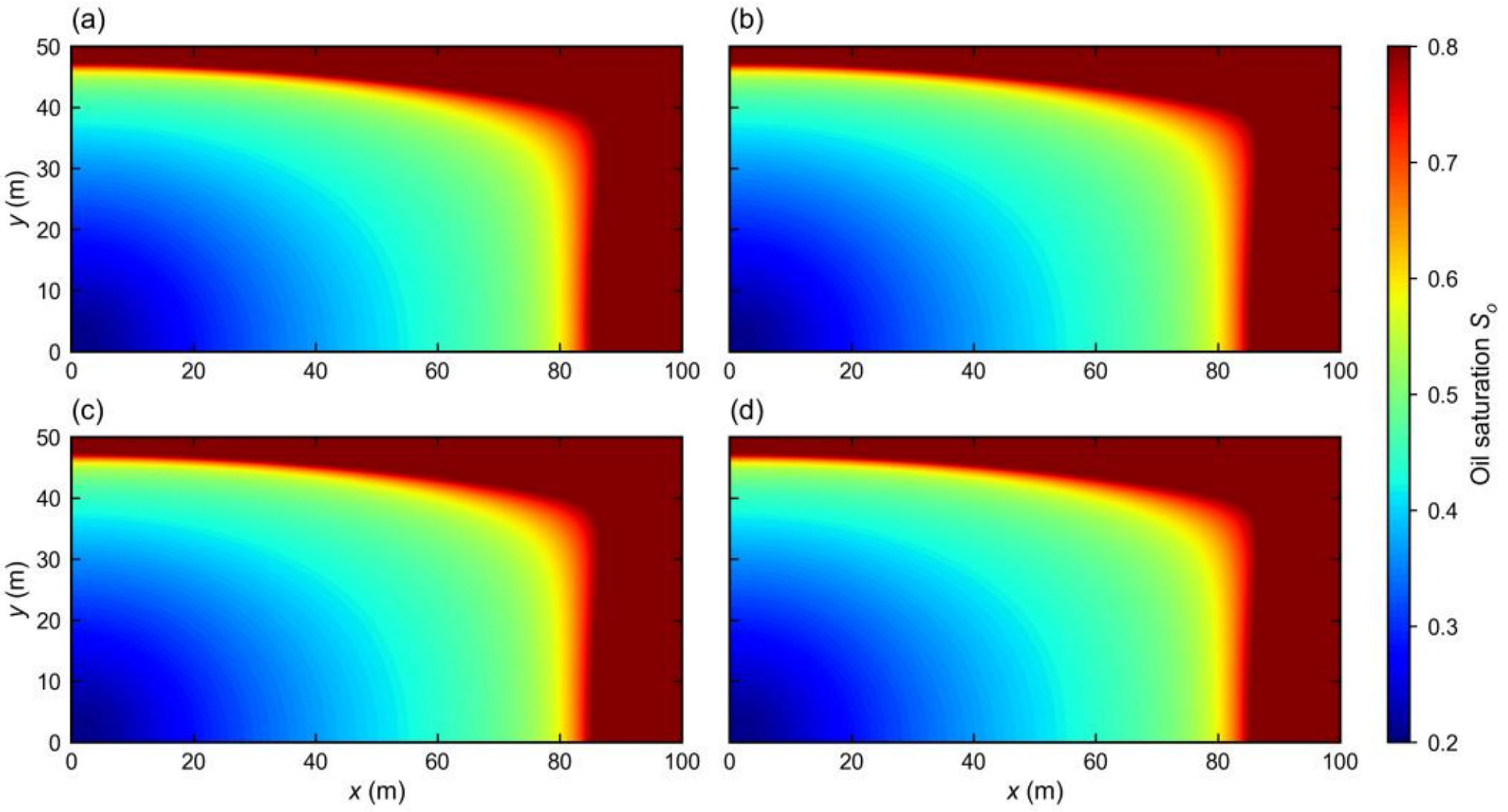

Fig. 6. Comparison of two-dimensional oil saturation distributions at the end of simulation in homogeneous Case 2 at $N = 2^{16}$: (a) LU, (b) GM, (c) Ex-Q, and (d) InEx-Q.

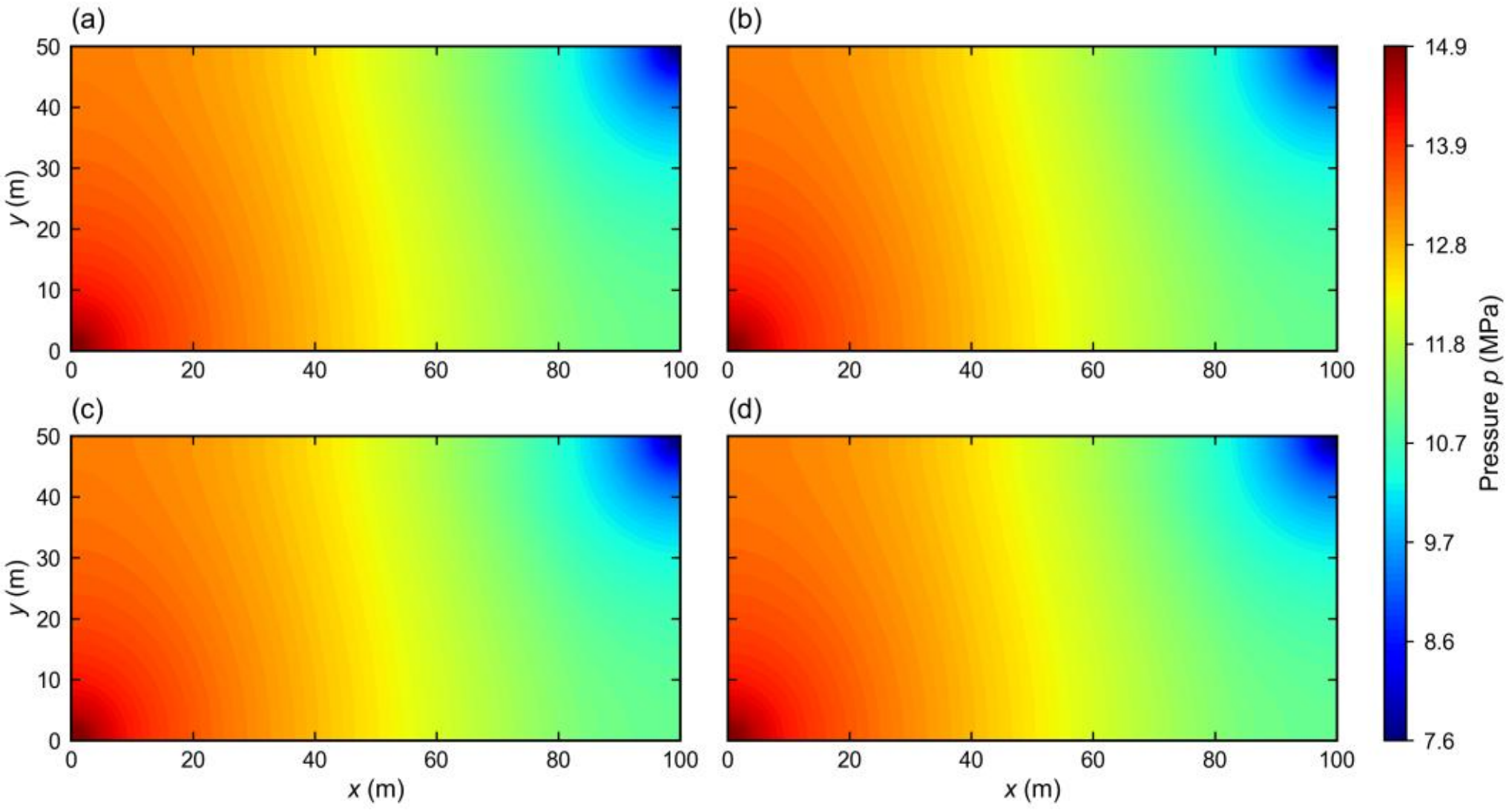

Fig. 7. Comparison of two-dimensional pressure distributions at the end of simulation in homogeneous Case 2 at $N = 2^{16}$: (a) LU, (b) GM, (c) Ex-Q, and (d) InEx-Q.

Table 8. Full-field deviations at the final time across matrix dimensions $N$ for the heterogeneous Case 2.

| Matrix dim. $N$ | Cond. num. $\kappa_1$ | $\delta_{L_2}(S_o)$ (GM vs LU) | $\delta_{L_2}(S_o)$ (Ex-Q vs GM) | $\delta_{L_2}(S_o)$ (InEx-Q vs Ex-Q) | $\delta_{L_2}(p)$ (GM vs LU) | $\delta_{L_2}(p)$ (Ex-Q vs GM) | $\delta_{L_2}(p)$ (InEx-Q vs Ex-Q) |
| --- | --- | --- | --- | --- | --- | --- | --- |
| $2^{10}$ | $6.96 \times 10^{5}$ | $3.22 \times 10^{-12}$ | $7.01 \times 10^{-13}$ | $2.51 \times 10^{-9}$ | $9.71 \times 10^{-11}$ | $2.83 \times 10^{-12}$ | $1.60 \times 10^{-8}$ |
| $2^{12}$ | $3.50 \times 10^{6}$ | $1.39 \times 10^{-10}$ | $6.76 \times 10^{-12}$ | $1.07 \times 10^{-8}$ | $2.12 \times 10^{-9}$ | $7.14 \times 10^{-11}$ | $7.15 \times 10^{-8}$ |
| $2^{14}$ | $1.48 \times 10^{7}$ | $3.46 \times 10^{-11}$ | $6.91 \times 10^{-12}$ | $1.25 \times 10^{-9}$ | $2.35 \times 10^{-10}$ | $6.18 \times 10^{-10}$ | $2.77 \times 10^{-9}$ |
| $2^{16}$ | $6.14 \times 10^{7}$ | $2.22 \times 10^{-10}$ | $7.87 \times 10^{-11}$ | $1.46 \times 10^{-8}$ | $9.20 \times 10^{-9}$ | $3.38 \times 10^{-10}$ | $9.62 \times 10^{-9}$ |

Table 9. Iteration counts, circuit resources, and peak memory across matrix dimensions $N$ for the heterogeneous Case 2.

| Matrix dim. $N$ | Newton steps (LU / GM / Ex-Q / InEx-Q) | Restarts (GM / Ex-Q / InEx-Q) | Inner steps (Ex-Q / InEx-Q) | Circuit calls (Ex-Q / InEx-Q) | Factor nnz (LU / ILU) | Peak memory (MB) (LU / GM / Ex-Q / InEx-Q) |
| --- | --- | --- | --- | --- | --- | --- |
| $2^{10}$ | 90 / 90 / 90 / 94 | 90 / 90 / 94 | 93 / 94 | 905 / 540 | 41989 / 37230 | 0.60 / 0.59 / 0.59 / 0.59 |
| $2^{12}$ | 130 / 130 / 130 / 139 | 141 / 141 / 139 | 157 / 139 | 1803 / 841 | 262933 / 210063 | 3.49 / 3.05 / 3.05 / 3.08 |
| $2^{14}$ | 202 / 202 / 202 / 215 | 369 / 369 / 217 | 424 / 250 | 9493 / 2297 | 1522389 / 1091247 | 19.35 / 15.12 / 15.12 / 15.17 |
| $2^{16}$ | 356 / 355 / 356 / 377 | 1468 / 1499 / 531 | 4323 / 1403 | 150872 / 30016 | 8436623 / 5175434 | 104.24 / 69.88 / 69.88 / 69.93 |

Table 10. Breakdown and total linear solve runtimes across matrix dimensions $N$ for the heterogeneous Case 2.

| Matrix dim. $N$ | ILU precond. (s) (GM / Ex-Q / InEx-Q) | Classical subspace (s) (GM / Ex-Q / InEx-Q) | CPU quantum sim. (s) (Ex-Q / InEx-Q) | Total linear solve (s) (LU / GM / Ex-Q / InEx-Q) |
| --- | --- | --- | --- | --- |
| $2^{10}$ | 0.257 / 0.250 / 0.259 | 0.082 / 0.081 / 0.056 | 0.136 / 0.086 | 0.211 / 0.339 / 0.467 / 0.401 |
| $2^{12}$ | 1.818 / 1.791 / 1.892 | 0.583 / 0.593 / 0.271 | 0.308 / 0.144 | 1.418 / 2.401 / 2.692 / 2.307 |
| $2^{14}$ | 14.971 / 15.034 / 18.396 | 6.940 / 7.132 / 2.710 | 1.907 / 0.494 | 50.742 / 21.911 / 24.073 / 21.600 |
| $2^{16}$ | 223.290 / 224.534 / 240.798 | 96.832 / 97.650 / 27.861 | 27.860 / 6.166 | 1223.176 / 320.122 / 350.044 / 274.825 |

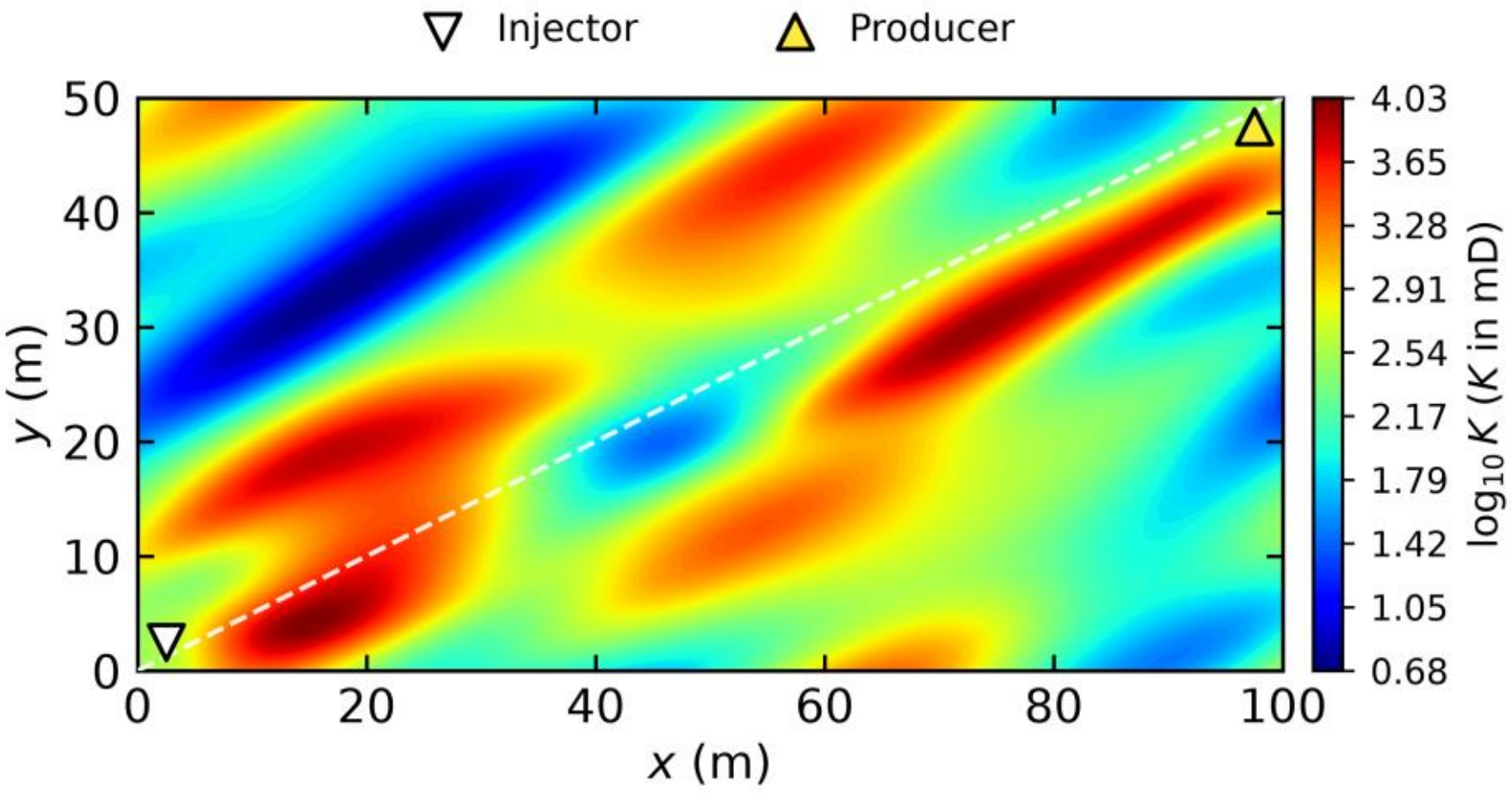

Fig. 8. Log-permeability $\log_{10} K$ field, diagonal well locations, and sampling path on the $N = 2^{16}$

fine grid in heterogeneous Case 2.

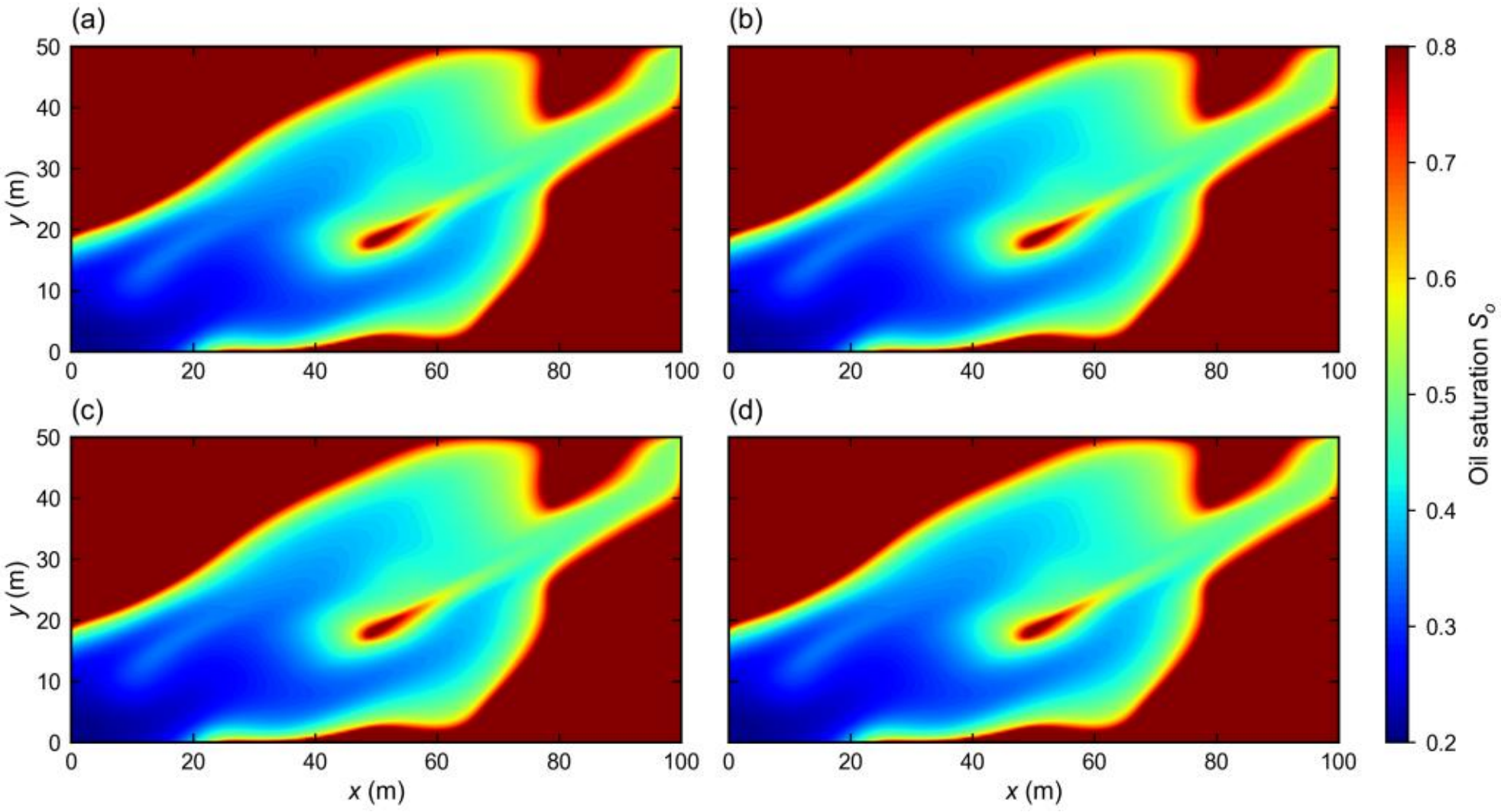

Fig. 9. Comparison of two-dimensional oil saturation distributions at the end of simulation in heterogeneous Case 2 at $N = 2^{16}$: (a) LU, (b) GM, (c) Ex-Q, and (d) InEx-Q.

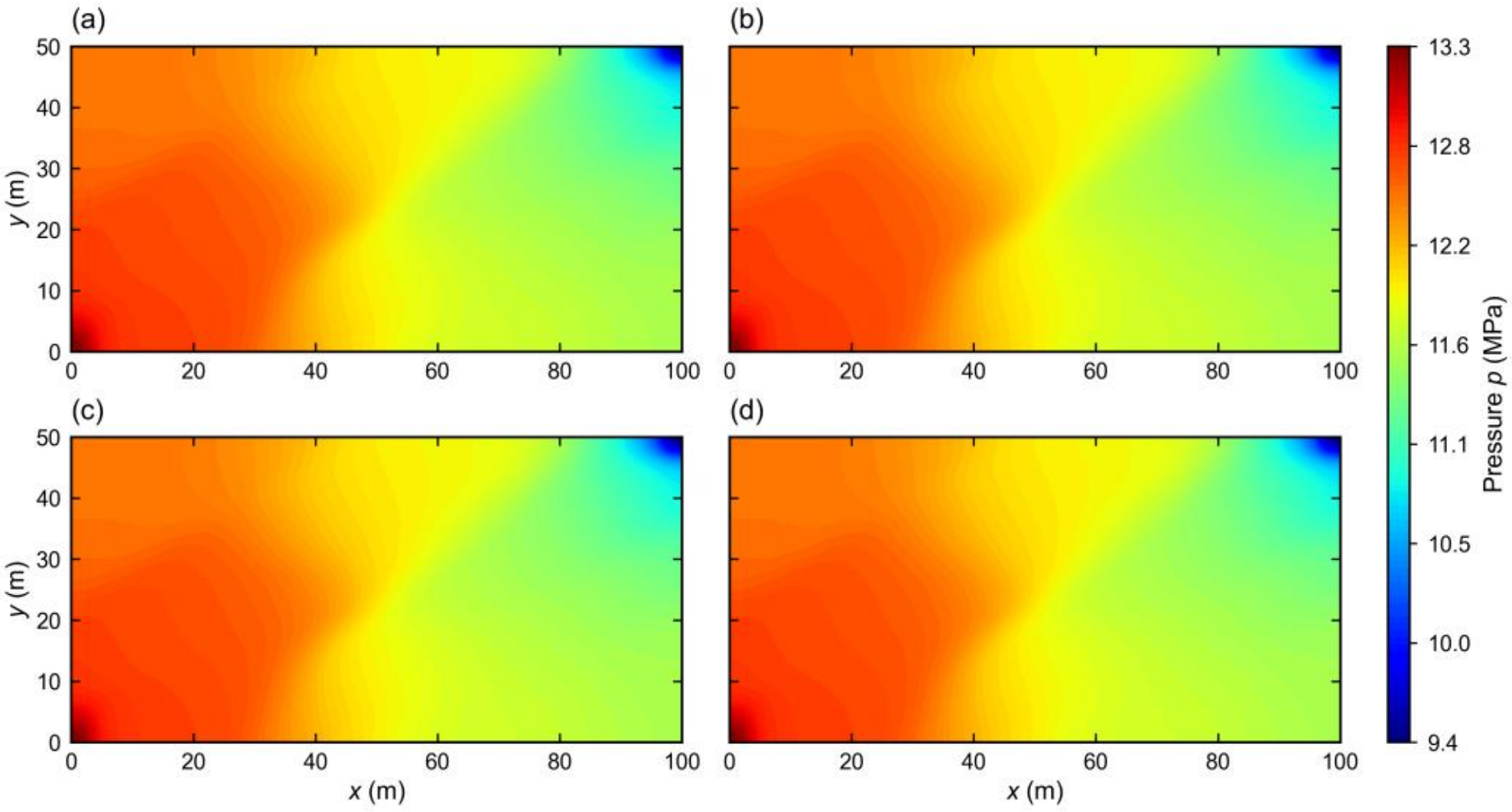

Fig. 10. Comparison of two-dimensional pressure distributions at the end of simulation in heterogeneous Case 2 at $N = 2^{16}$: (a) LU, (b) GM, (c) Ex-Q, and (d) InEx-Q.

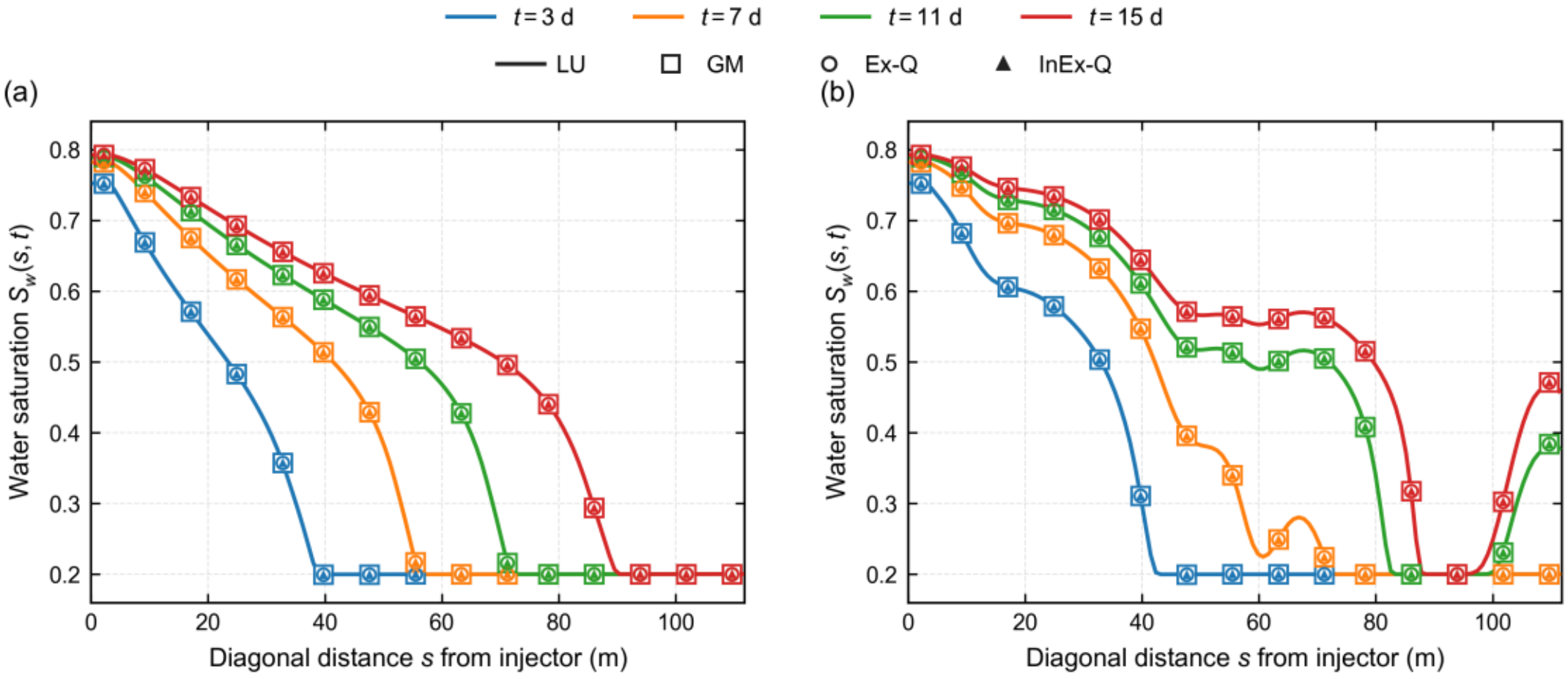

Fig. 11. Water saturation profiles along the lower-left to upper-right main diagonal at four characteristic times in Case 2 at $N = 2^{16}$: (a) homogeneous case and (b) heterogeneous case.

## 4.3 Case 3

This case constructs a three-dimensional SPE 10 submodel from the top four layers of the North Sea Tarbert channelized sandstone formation to evaluate cross-dimensional scalability in an anisotropic strongly heterogeneous reservoir with multilayer vertical wells [32]. The three-dimensional domain measures 670.56 m × 365.76 m × 2.4384 m and is discretized into $N_x \times N_y \times N_z = 220 \times 60 \times 4$ for a total of $N_c = 52{,}800$ cells, giving matrix dimension $N = 105{,}600$ and 1,363,996 Jacobian nonzeros. In the diagonal permeability tensor $\boldsymbol{K} = \mathrm{diag}(K_x, K_y, K_z)$, horizontal permeability $K_x = K_y$ spans from $7.13 \times 10^{-4}$ mD to $2.00 \times 10^{4}$ mD with a contrast ratio of $2.81 \times 10^{7}$, while vertical permeability $K_z$ ranges from $7.13 \times 10^{-8}$ mD to $6.00 \times 10^{3}$ mD to capture interlayer crossflow. All outer boundaries are closed, and 9 vertical wells arranged in a five-injector, four-producer pattern penetrate all four layers with wellbore radius $r_w = 0.10$ m. Perforated layers in each well share a common BHP and allocate layer rates via anisotropic Peaceman well indices. The five injectors INJ-1 to INJ-5 at the four corners and center operate at a constant water injection rate of 28.0 $m^3/d$ each, and the four producers PROD-1 to PROD-4 operate at a constant total liquid rate of 35.0 $m^3/d$ each. Both initial pressure and reference pressure are 30.0 MPa, initial water saturation is 0.20, giving initial oil saturation $S_o = 0.80$, and all rock-fluid and solver parameters match the two-dimensional cases. The simulation advances for 100 steps with $\Delta t = 1.0$ d to 100.0 d.

Tables 11 to 13 report the chain deviations, iteration counts, and runtime breakdowns over 100.0 d for the $N = 105{,}600$ three-dimensional system. Although the matrix dimension is only 1.61 times the finest two-dimensional grid with $2^{16}$, sparse LU factor nonzeros jump more than fivefold to 50,454,525, or 36.99 times the original Jacobian nonzeros. Peak memory reaches 592.43 MB, and direct factorization across 381 Newton steps takes 24,395.594 s, or about 6.78 hours. This growth comes from three-dimensional seven-diagonal coupling and cross-layer well terms, which turn nested-dissection separators from one-dimensional lines into two-dimensional planes [22, 24] and cause severe fill-in. At a condition number of $9.81 \times 10^{6}$ and without parameter retuning, both 2-qubit quantum solvers hold incomplete factor nonzeros to 10,844,629 and cut peak memory to 144.00 MB, a 75.7% reduction relative to sparse direct LU. Ex-Q finishes the linear solves in 1,323.310 s, achieving an 18.44× speedup over LU. Even with 3.279 s of CPU adjoint circuit simulation, its total runtime is only 3.2% above pure classical exact GMRES at 1,282.515 s, while full-field relative deviations from GMRES across all 52,800 cells stay at $1.09 \times 10^{-12}$ for oil saturation and $1.07 \times 10^{-11}$ for pressure. InEx-Q finishes in 1,797.039 s, which is 13.58× faster than LU, staying within $1.15 \times 10^{-9}$ in oil saturation and $9.93 \times 10^{-9}$ in pressure of Ex-Q.

Tables 12 and 13 show a different efficiency trade-off in the three-dimensional 100-step run than in the two-dimensional tests. For quantum resources and subspace projection, InEx-Q still holds a clear lead over Ex-Q: it cuts total quantum circuit calls by 50.2%, from 15,790 to 7,861, lowers CPU quantum simulation time to 1.474 s, accounting for 0.08% of total runtime, reduces outer subspace restarts by 26.1%, from 928 to 686, and trims classical subspace projection time by 39.3% to 74.089 s. In total wall-clock time, however, Ex-Q finishes 473.729 s faster than InEx-Q. The reason is straightforward. At a fine 1.0 d time step in three dimensions, single-step saturation changes are mild, so exact Newton needs only 381 iterations over 100 steps, averaging 3.81 per step. Meanwhile, each three-dimensional sparse ILU factorization on this three-dimensional grid takes about 3.17 s, accounting for 90.5% to 95.8% of total solve time in both quantum methods. Relaxing the linear tolerance in InEx-Q adds 157 outer Newton iterations across the 100 steps, or 1.57 extra per step, and those extra ILU factorizations add 523.412 s, outweighing the 49.683 s saved in subspace projection and variational optimization. This contrast between the two-dimensional and three-dimensional cases clarifies when to use each solver. When fine time steps make classical three-dimensional preconditioning the main cost, Ex-Q gives the lowest wall-clock time by keeping outer Newton steps to a minimum. When quantum shot budgets are tight, or when strong shock damping and ill-conditioning stall the subspace solver, InEx-Q cuts circuit calls and outer restarts severalfold. Because the real-amplitude analytical adjoint simulator removes dispatch overhead from general-purpose quantum frameworks, it also exposes the classical preconditioning bottleneck clearly. On real NISQ hardware, where finite measurement shots, parameter-shift gradients, and classical-quantum communication dominate runtime, wall-clock cost scales with total quantum circuit calls. In that setting, cutting circuit calls by 50.2% to 80.1% across all cases makes InEx-Q especially valuable.

Figs. 12 to 16 show the three-dimensional SPE 10 submodel flow evolution over 100.0 d. Fig. 12 displays the stacked log-permeability fields for Layers 1 to 4 along with the five-injector, four-producer layout. Figs. 13 and 14 confirm that all four solvers produce identical oil saturation channels and pressure fields in Layer 4. Fig. 15 illustrates the uneven vertical sweep computed by InEx-Q across the four layers. Because Layers 4 and 3 contain broad, connected high-permeability zones, they carry most of the waterflood, reducing their layer-average oil saturations from 0.800 to 0.665 and 0.717 by 100.0 d. Layer 1 has a local high-permeability zone in the northeast fed by INJ-4, bringing its average oil saturation down to 0.738. Layer 2 is mostly tight rock and remains the least swept, at 0.757. This combined vertical and areal heterogeneity governs the 100-day well curves in Fig. 16. In Fig. 16(a), PROD-1 breaks through first on day 10 and reaches a water cut of 0.768 by day 100. PROD-2 breaks through on day 18 along a narrow streak, so limited feed width keeps its water cut rising slowly to 0.288. PROD-3 breaks through on day 20, accelerates again around day 72, and finishes at 0.620. PROD-4 lies in a flank transition zone and produces water-free oil until day 35; after day 70, a secondary front arrives and pushes its water cut to 0.350, passing PROD-2 near day 84. In Fig. 16(b), the BHPs of INJ-1, INJ-5, PROD-1, and PROD-4 also match closely across all four solvers.

Table 11. Progressive chain full-field deviations across all 52,800 three-dimensional cells at the end of simulation in Case 3 at $N$ = 105,600.

| Model pair | $\delta_{L_2}(S_o)$ | $\delta_\infty(S_o)$ | $\delta_{L_2}(p)$ | $\delta_\infty(p)$ (MPa) |
| --- | --- | --- | --- | --- |
| GM vs LU | $4.36 \times 10^{-11}$ | $1.59 \times 10^{-9}$ | $2.15 \times 10^{-10}$ | $8.61 \times 10^{-9}$ |
| Ex-Q vs GM | $1.09 \times 10^{-12}$ | $4.09 \times 10^{-11}$ | $1.07 \times 10^{-11}$ | $3.48 \times 10^{-10}$ |

| Model pair | $\delta_{L_2}(S_o)$ | $\delta_{\infty}(S_o)$ | $\delta_{L_2}(p)$ | $\delta_{\infty}(p)$ (MPa) |
|---|---|---|---|---|
| InEx-Q vs Ex-Q | $1.15 \times 10^{-9}$ | $7.27 \times 10^{-8}$ | $9.93 \times 10^{-9}$ | $3.90 \times 10^{-7}$ |

Table 12. Iteration counts, circuit resources, and peak memory of the four models in Case 3 at $N$ = 105,600.

| Solver | Cond. num. $\kappa_1$ | Newton steps | Restarts | Inner steps | Circuit calls | Factor nnz | Peak memory (MB) |
|---|---|---|---|---|---|---|---|
| LU | $9.81 \times 10^{6}$ | 381 | - | - | - | 50454525 | 592.43 |
| GM | $9.81 \times 10^{6}$ | 381 | 927 | - | - | 10844629 | 144.00 |
| Ex-Q | $9.81 \times 10^{6}$ | 381 | 928 | 1005 | 15790 | 10844629 | 144.00 |
| InEx-Q | $9.81 \times 10^{6}$ | 538 | 686 | 713 | 7861 | 10844629 | 144.00 |

Table 13. Breakdown and total linear solve runtimes of the four models in Case 3 at $N$ = 105,600.

| Solver | Direct LU (s) | ILU precond. (s) | Classical subspace (s) | CPU quantum sim. (s) | Total linear solve (s) |
|---|---|---|---|---|---|
| LU | 24395.594 | - | - | - | 24395.594 |
| GM | - | 1163.943 | 118.572 | - | 1282.515 |
| Ex-Q | - | 1198.064 | 121.967 | 3.279 | 1323.310 |
| InEx-Q | - | 1721.476 | 74.089 | 1.474 | 1797.039 |

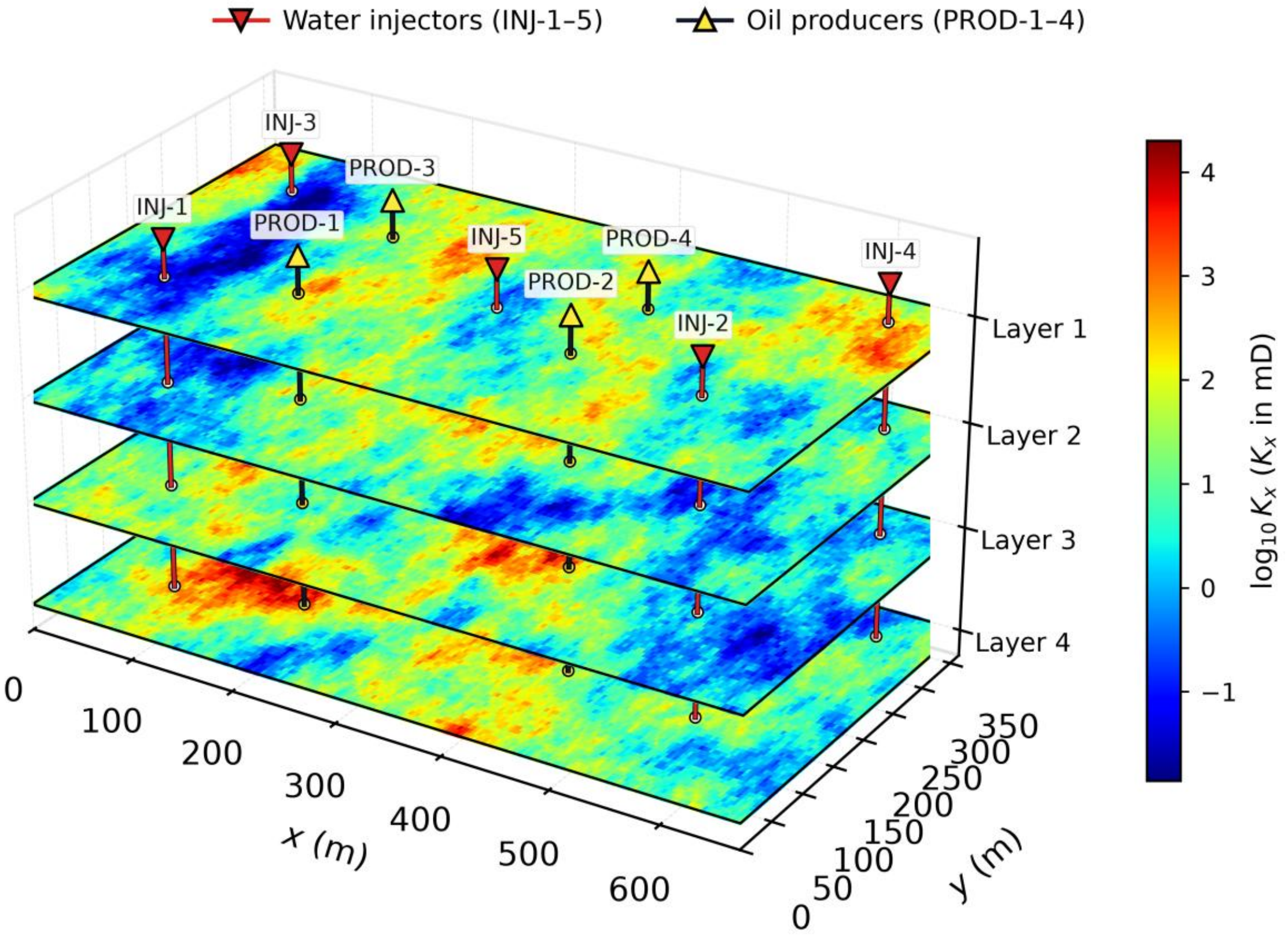

Fig. 12. Horizontal log-permeability $\log_{10} K_x$ distributions across Layers 1 to 4 and layout of the nine penetrating vertical wells in the three-dimensional SPE 10 submodel in Case 3.

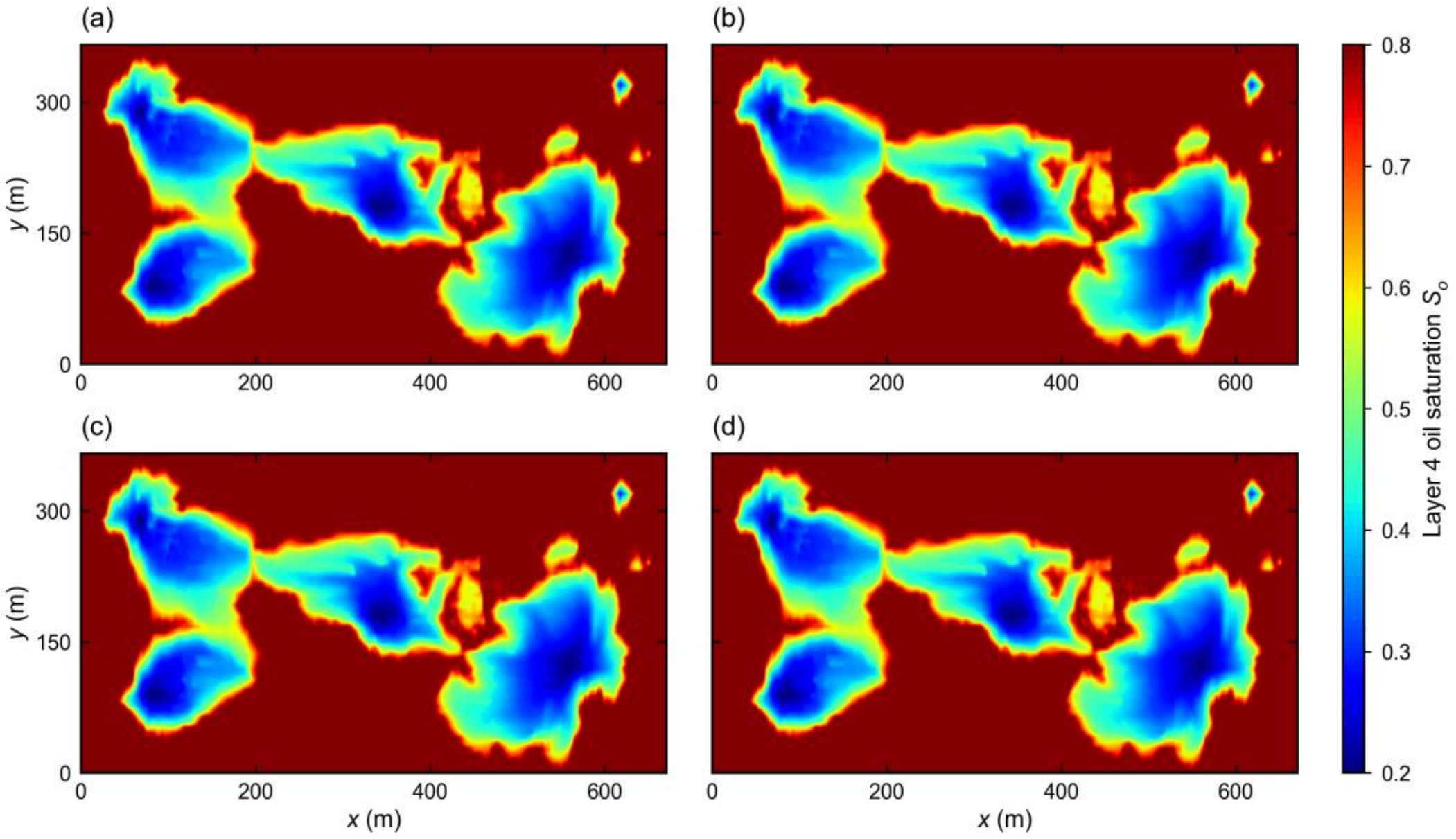

Fig. 13. Comparison of oil saturation distributions in Layer 4 at the end of simulation in Case 3: (a) LU, (b) GM, (c) Ex-Q, and (d) InEx-Q.

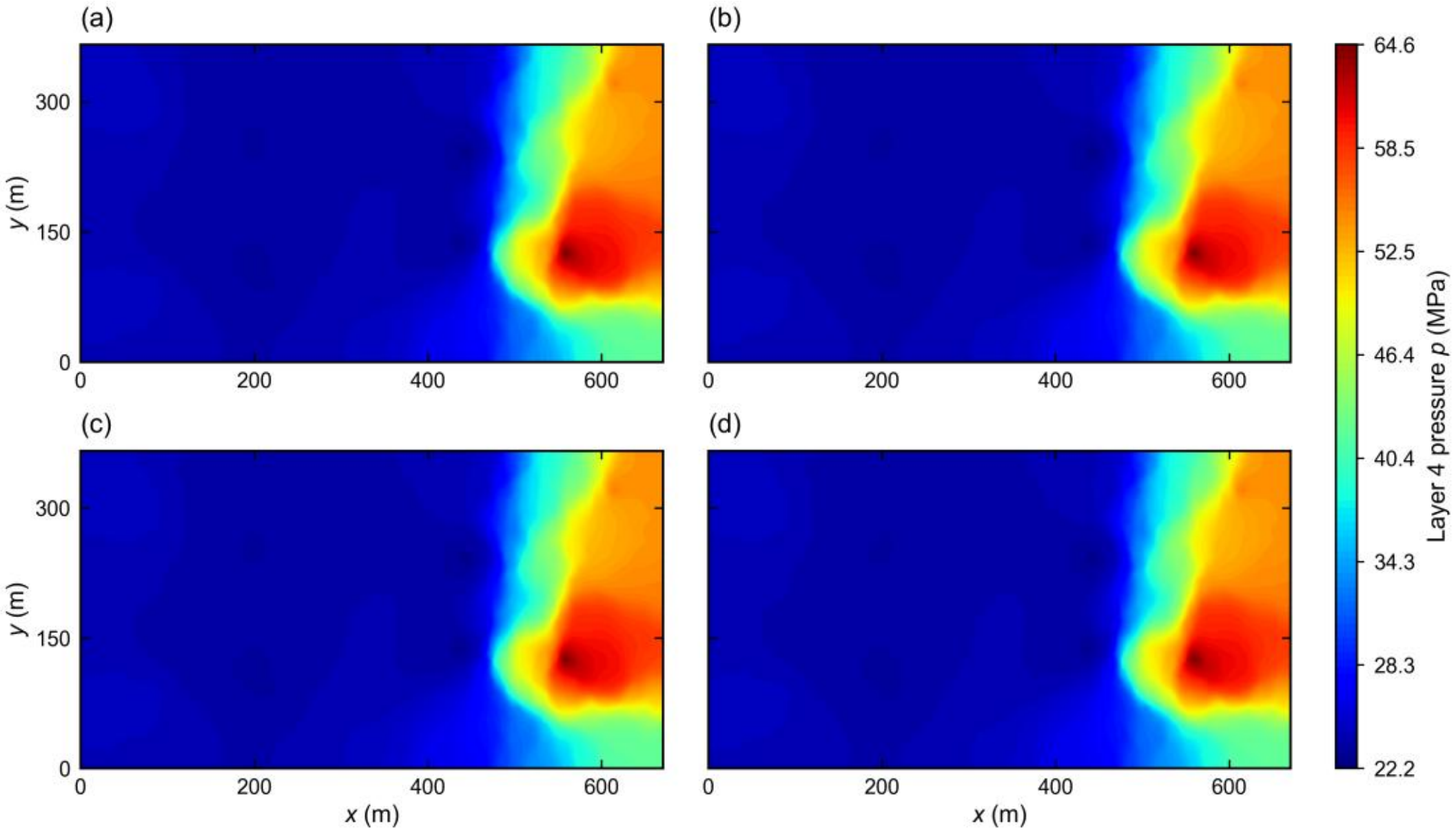

Fig. 14. Comparison of pressure distributions in Layer 4 at the end of simulation in Case 3: (a) LU, (b) GM, (c) Ex-Q, and (d) InEx-Q.

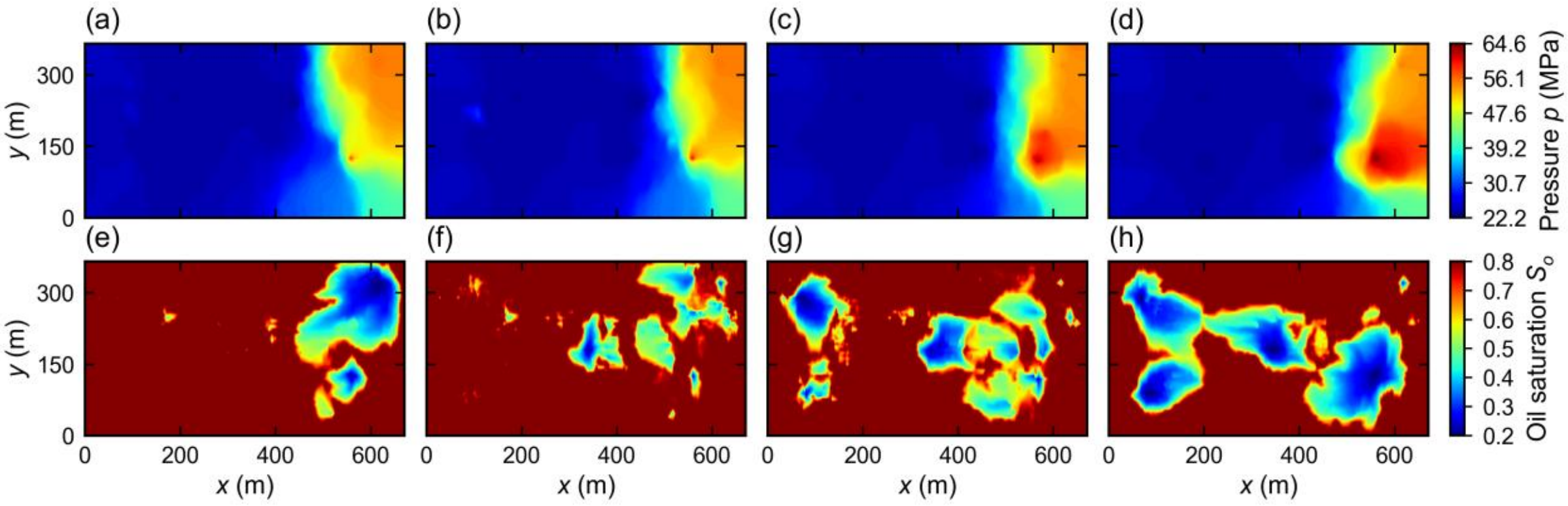

Fig. 15. Layerwise spatial distributions at the end of simulation computed by InEx-Q in Case 3: (a)-(d) pressure distributions in Layers 1 to 4, and (e)-(h) oil saturation distributions in Layers 1 to 4.

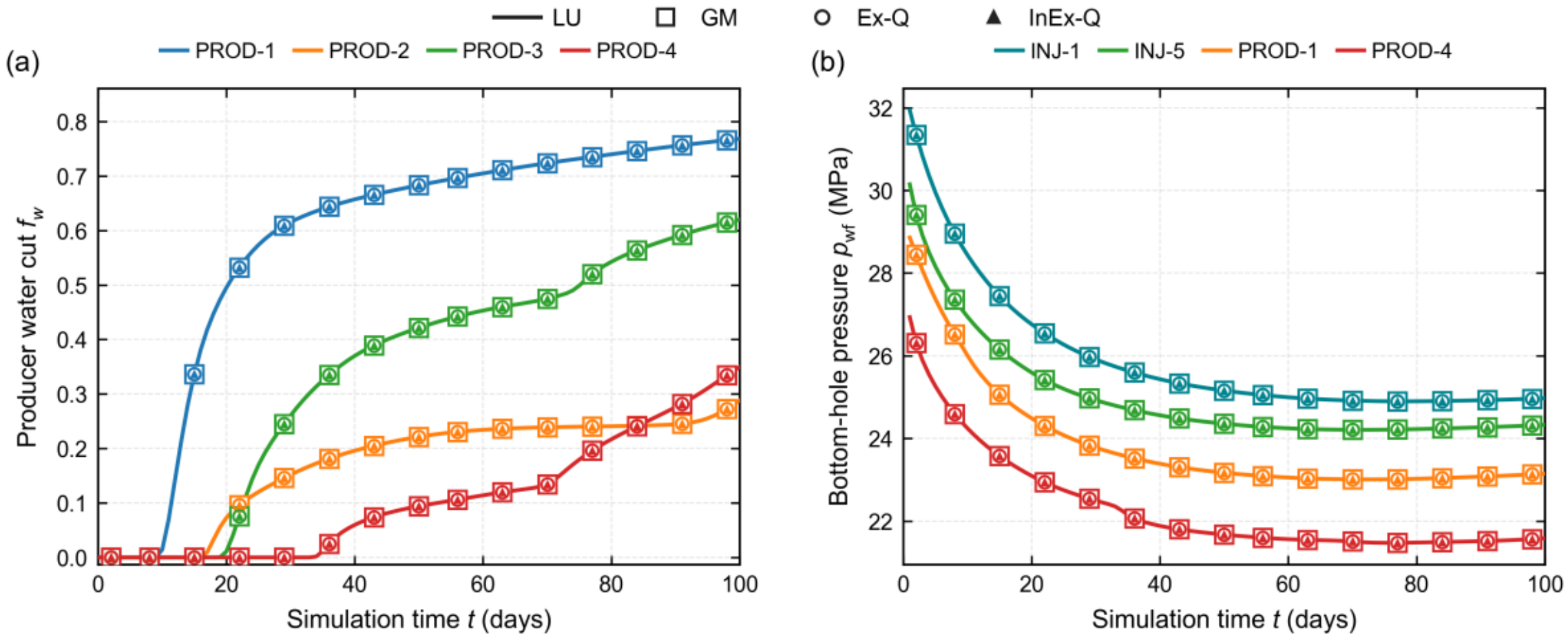

Fig. 16. Comparison of well dynamic curves over the 100.0 d simulation in Case 3: (a) water cut curves of the four producers and (b) BHP curves of representative injectors and producers.

# 5 Conclusions

Large nonsymmetric, ill-conditioned sparse linear solves are the main bottleneck across multi-step Newton iterations in fully implicit oil-water two-phase reservoir simulation. To address this, we developed two hybrid solvers that pair exact and inexact Newton iterations with a right-preconditioned subspace iterative quantum linear solver. Under a fully implicit block FVM discretization, both methods use row infinity-norm equilibration, sparse incomplete LU right preconditioning, and Arnoldi-Givens orthogonal projection to compress each high-dimensional Jacobian system onto a low-dimensional dense subspace. The reduced problem is solved with an ancilla-free real-amplitude variational ansatz, multi-step orthogonal residual recursion, and QRAM-free random spanning-tree sparse state tomography. The exact Newton-quantum method holds a fixed tight tolerance to keep outer nonlinear iterations low. The inexact Newton-quantum method instead pairs dynamic forcing terms, linked inner-outer tolerances, and Rayleigh-quotient target-loss early stopping to skip redundant circuit evaluations during waterflood front damping.

We benchmarked both solvers against a classical sparse LU direct solver and equal-dimension exact restarted GMRES on three problems: two-dimensional constant-pressure waterflooding, homogeneous and heterogeneous closed-reservoir well patterns, and a three-dimensional multilayer SPE 10 submodel with five injectors and four producers. Across all cases, the exact Newton-quantum method matches classical exact restarted GMRES to within $10^{-12}$ to $10^{-8}$ in relative oil saturation. It runs 3.60× to 4.58× faster than sparse LU on two-dimensional $N = 2^{16}$ homogeneous grids and 18.44× faster on the three-dimensional SPE 10 submodel. Keeping relative oil saturation accuracy between $10^{-9}$ and $10^{-5}$, the inexact Newton-quantum method cuts quantum circuit calls by 50.2% to 80.1% relative to the exact quantum method. At $2^{16}$, it speeds up the two-dimensional constant-pressure and homogeneous well-pattern runs to 3.69× and 4.61× over sparse LU. When strong heterogeneity drives a 34.4-fold jump in condition number, it also reduces outer subspace restarts by roughly 64% compared with both exact GMRES and Ex-Q, running 1.27× faster than Ex-Q and 4.45× faster than sparse LU. On the three-dimensional multilayer submodel, both quantum solvers lower peak memory by 75.7% and reach total speedups of 18.44× and 13.58×.

Runtime breakdowns for the three-dimensional SPE 10 submodel show that, with the real-amplitude analytical adjoint simulator, CPU simulation of the 2-qubit variational circuit takes only 0.25% of total solve time for Ex-Q and 0.08% for InEx-Q. Classical single-level sparse ILU factorization accounts for 90.5% to 95.8%. Under fine three-dimensional time steps, the exact Newton-quantum method therefore finishes faster in wall-clock time because it requires fewer outer Newton iterations. The inexact Newton-quantum method, on the other hand, is clearly preferable when quantum circuit budgets are tight or when severe ill-conditioning stalls subspace convergence. As the working qubit count $n_q$ increases to support larger projection subspaces, the costs of the shallow variational circuit and spanning-tree tomography scale only polynomially with $n_q$. In future work, we plan to introduce two-stage CPR algebraic multigrid preconditioning tailored to coupled elliptic-hyperbolic multiphase flow to cut classical preprocessing costs on ultra-large three-dimensional grids, extend the framework to black-oil and compositional models, and validate the solver on physical quantum hardware.

## Declaration of Generative AI Use

During the preparation of this paper, the authors used generative AI tools to improve readability and language expression. After using these tools, the authors carefully reviewed and edited all content and take full responsibility for the accuracy and integrity of the paper.

## Acknowledgements

Prof. Rao thanks the Natural Science Foundation of Hubei Province General Program (Grant No.

2026AFB760), the National Natural Science Foundation of China (NSFC) General Program (Grant No. 52574028), and the National Science and Technology Major Project of China (Grant No. 2025ZD1401106) for financial support.